\documentclass[10pt]{article}
\usepackage[hmargin=2.5cm,vmargin=2.5cm]{geometry}

\usepackage{amssymb, framed, amsthm,mathtools,cancel,mathrsfs,xcolor,mathdots,graphicx,enumitem,tikz}

\usetikzlibrary{patterns, decorations.markings,arrows, calc}

\usepackage[english]{babel}
\definecolor{shadecolor}{rgb}{0.9, 0.9, 0.86}

\usepackage[colorlinks=true, pdfstartview=FitV, urlcolor=blue, citecolor=red, linkcolor=blue, unicode, backref=page]{hyperref}
\usepackage[T1]{fontenc}
\usepackage[landscape=true]{pdflscape}
\def\Id {\mathrm {Id}}
\def\Z{\mathbb{Z}}

\def\div{{\mathrm {div}}}
\def\C{\mathbb{C}}
\def\QED{\hfill $\blacksquare$\par\vskip 5pt}
\def\R{\mathbb{R}}
\def\wt{\widetilde}

\def\d{\mathrm{d}}
\def\e{\mathrm{e}}
\let\idotless\i
\renewcommand{\i}{\mathrm{i}}
\def\PV{\mathrm{PV}}
\def\Supp{\mathrm{Supp}}

\def\res{\mathop{\mathrm {res}}\limits_}
\newcommand{\tr}{\mathrm{tr}\,}

\def\bea#1\eea{\begin{align}#1\end{align}}

\DeclareMathOperator{\coker}{coker}
\DeclareMathOperator{\Ran}{Ran}

\def\be{\begin{equation}}
\def\ee{\end{equation}}

\newtheorem{theorem}{Theorem}[section]

\newtheorem{lemma}[theorem]{Lemma}
\newtheorem{proposition}[theorem]{Proposition} 

\newtheorem{RH}[theorem]{Riemann--Hilbert problem}

\newtheorem{remark}[theorem]{Remark}
\newtheorem{example}[theorem]{Example}

\allowdisplaybreaks
\numberwithin{equation}{section}
\def \1{\mathbf 1}
\def \le{\left}
\def \ri{\right}
\begin{document}

\begin{flushright}
\end{flushright}
\vspace{0.2cm}
\begin{center}
\begin{Large}
\textbf{\large }\\

\textbf{ 
Integrable kernels on Riemann surfaces, Riemann-Hilbert problems, and Fredholm determinants}
\end{Large}
\end{center}
\bigskip
\begin{center}
\begin{large} {Marco
Bertola}$^{\dagger}$\footnote{Marco.Bertola@concordia.ca}, 
{Giulio Ruzza}$^{\ddagger}$ \footnote{gruzza@ciencias.ulisboa.pt}
\end{large}
\\
\bigskip
\begin{small}
$^{\dagger}$ {\em Department of Mathematics and
Statistics, Concordia University\\ 1455 de Maisonneuve W., Montr\'eal, Qu\'ebec,
Canada H3G 1M8} \\
$^{\ddagger}$ {\em CEMS.UL, Departamento de Ci\^encias Matem\'aticas, Faculdade de Ci\^encias da Universidade de Lisboa, \\Campo Grande Edif\'{\idotless}cio C6, 1749-016, Lisboa, Portugal} \\
\end{small}
\end{center}

\bigskip
\begin{center}{\bf Abstract}\\
\end{center}
We extend the theory of integrable operators of Its--Izergin--Korepin--Slavnov type to contours embedded in a compact Riemann surface, $\mathcal R$,  replacing the genus-zero scalar Cauchy kernel by the matrix Cauchy kernel associated with the Tyurin data of a framed vector bundle on $\mathcal R$.
We then formulate a Riemann--Hilbert problem whose unique solvability is equivalent to the invertibility of the operator;  the resolvent operator is again integrable and its kernel is expressed in terms of the solution to the Riemann--Hilbert problem and the matrix Cauchy kernel of an associated vector bundle.
In contrast with the genus-zero case, existence of a solution to the Riemann--Hilbert problem does not imply uniqueness, and the geometric origin of this phenomenon is the non-vanishing 
of the first cohomology group of the associated bundle.
We finally derive variational formul{\ae} for the corresponding Fredholm determinant in terms of the Riemann--Hilbert solution, the associated Fay connections, and variations of the Tyurin data.
 \\[10pt]
\setcounter{tocdepth}{5}

{
\hypersetup{linkcolor=black}
\tableofcontents
}

\section{Introduction and Results}
In the theory of integrable systems  a particular relevance is played by Fredholm determinants of operators that depend on parameters and their derivatives with respect to those parameters. 

In \cite{ItsIzerginKorepinSlavnov} the special role that operators with kernels of a special  form was recognized, subsequently  referred to as {\it integrable kernels}:  these are kernels of bounded operators acting on the $L^2$-space of (union of) contour(s) in the complex plane with the distinctive property that their commutator with the complex multiplication operator is an operator of finite rank $r$. Namely, we are discussing operators $\bf K$ with a kernel, $K(z,w)$,  of the form\footnote{Note that we have chosen the opposite sign convention in the denominator of the kernel in \eqref{introIIKS} to better match our setup. Of course this is only a matter of choice.} 
\bea
\label{introIIKS} 
K(z,w)= \frac {{\bf u}(w)^\top {\bf v}(z)}{w-z},\qquad {\bf v}, {\bf u}: \gamma \to \C^r, \quad {\bf u}(z)^\top {\bf v}(z) \equiv 0,
\eea
where the operator acts as follows
\be
{\mathbf K}[\varphi](z)\,=\, \int_{\gamma} K(z,w) \varphi(w) \d w\,.
\ee
One of the key features of these kernels is that  their resolvent operator ${\bf R}$, defined by
\be
(\Id - {\bf K}) \circ (\Id + {\bf R} )\,=\,{\Id}\,,
\ee
is of the same form, and it can be expressed in terms of the solution to a {\it Riemann--Hilbert problem} (RHP). 
Indeed, the invertibility of the operator $\Id- {\bf K}$ \cite{ItsIzerginKorepinSlavnov, HarnadIts2002} is  equivalent to the solvability of a RHP in the complex plane, i.e., a boundary value problem for a matrix-valued holomorphic function $\Gamma: \C\setminus \gamma \to {\rm SL}_r(\C)$, admitting continuous boundary values along $\gamma$ which satisfy the condition 
\be
\label{RHPintro}
\Gamma(z_+) \,=\, \Gamma(z_-) \,\bigl(\1 + 2\pi\i {\bf v}(z) {\bf u}^\top (z)\bigr), \quad  z\in \gamma,
\ee
together with an arbitrary normalization condition that is usually taken as $\Gamma(\infty)=\1$ (we are assuming $\gamma$ is bounded; of course one can allow the contour to extend to infinity but in that case one has to impose suitable decay conditions for the vectors ${\bf u},{\bf  v}$). This RHP admits a solution if and only if the Fredholm determinant\footnote{For the benefit of this  informal discussion we assume that the operator $\mathbf K$ is of trace class, but it is enough to assume that it is Hilbert--Schmidt, in which case one {\it defines} $\det(\Id-\mathbf K) = {\det}_2(\Id-\mathbf K)\, \exp\bigl(-\int_\gamma K(z,z)\d z\bigr)$. See below.} $\det (\Id - \mathbf K)\neq 0$.
\par\vskip 5pt

Depending on the context, Fredholm determinants of operators of this type take physical meaning.
For example, in the eighties, M.~Jimbo, T.~Miwa, Y.~Mori and M.~Sato expressed the density matrix of the impenetrable Bose gas  in terms of a  Painlev\'e~V transcendent,  by computing the Fredholm determinant of the sine kernel $K_{\sin}$ restricted to a finite interval \cite{JMMS1980}.
This appears to have been one of the first occurrences in the literature of the idea later formalized and extended by A.~Its, A.~Izergin, V.~Korepin, and N.~Slavnov (IIKS) in  \cite{ItsIzerginKorepinSlavnov} and then used also in \cite{IIK1990, IIKV1992, KorepinSlavnov1990}.
Fredholm determinants of this type then appeared famously in the work of C.~Tracy and H.~Widom \cite{TracyWidom1994Airy} to express the fluctuations of the largest eigenvalue of a random Gaussian matrix.
In the context of determinantal point processes \cite{Soshnikov} Fredholm determinants express the \textit{gap probability} (sometimes called in the literature \textit{emptiness formation probability}), namely, the probability that no particles of a determinantal point field are in a certain region of the configuration space. A classical review by P.~Deift \cite{Deift1999}  illustrates the wide range of applicability of the notion to random matrices, orthogonal polynomials, statistical mechanics.
To this one must also mention the application to inverse monodromy problems \cite{HarnadIts2002}.
\par\vskip 5pt

The notion is also perfectly suited for investigation of asymptotic properties (with respect to parameters) using the nonlinear steepest descent method for RHPs~\cite{DeiftZhou}.
\par\vskip 5pt

The list of papers that employ the notion is vast and we mention here only a partial, inevitably biased,  selection 
\cite{TracyWidom1994F, TracyWidom1994Bessel, DIZ1997, Deift1999Book, Borodin2000, BorodinOlshanski2000, BorodinDeift2002, HarnadIts2002, BertolaCafassoTransition, BertolaCafasso3, Girotti2014, BaikDeiftSuidan}.
 
\subsection*{Description of  results}
The goal of this manuscript is to generalize the theory of integrable kernels so that  the contour $\gamma$ is embedded in a smooth, compact, Riemann surface $\mathcal R$ of genus $g\geq 1$. 

Let us briefly explain the main obstacles. On a surface $\mathcal R$ there is no global coordinate $z$ and hence, to begin with, the characteristic Cauchy  denominator, $(z-w)$, of integrable kernels must be substituted by a more intrinsic object. The reader with some experience may immediately suggest to replace the expression $\omega_0(w,z) = \frac{\d w}{w-z}$ (the Cauchy kernel) with a suitable   third--kind differential. Indeed $\omega_0(w,z)$ on $\mathbb C\mathbf P^1$ is the unique differential in the variable $w$ with two simple poles at $w=z$ and $w=\infty$, and opposite residues $\pm 1$. With respect to $z$ it is the (unique) meromorphic function with a simple pole at $z=w$ and a simple zero at $z=\infty$. Thus the first attempt would be to replace it with a third-kind differential $ \omega_g(q,p)$, that is a differential in the variable $q$ with a simple pole at $q=p$ and at $q= \infty$, for some arbitrarily chosen $\infty\in \mathcal R$ and with opposite residues $\pm1$.
The first problem is that there is an affine space of dimension $g$ of such objects.
In the theory of Riemann surfaces \cite{FayTheta, Zverovich, GusmanRodin, Rodin} the arbitrariness is disposed of by the choice of a divisor $\mathscr D$ of degree $g$ (i.e. $g$ points on the surface, counted with multiplicity), with the requirement that $\omega_g(q,p)$ vanishes at $q\in\Supp(\mathscr D)$ of the corresponding order.
This, by a simple Riemann--Roch computation, fixes $\omega_g(q,p)$ uniquely  (for generic $\mathscr D$) and then it also follows that $\omega_g(q,p)$ with respect to $p$ is a meromorphic function with poles at $p=q, \mathscr D$ and a simple zero at $p=\infty$. Thus the first attempt at a generalization would be to fix the following data:
\begin{enumerate}
\item A Riemann surface $\mathcal R$ and a point $\infty\in \mathcal R$;
\item A (disjoint union  of) smoothly embedded contour(s) $\gamma\subset \mathcal R$;
\item Two vector valued smooth functions ${\bf u}, {\bf v} :\gamma \to \C^n$ with the property 
\be
{\bf u}(p)^\top {\bf v}(p)\equiv 0, \ \ \ p\in \gamma;
\ee
\item a generic (i.e., non-special) divisor $\mathscr D$ of degree $g$ and its corresponding Cauchy kernel (third-kind differential) $\omega_g(q,p)$;
\item an integral operator ${\mathbf K}:L^2(\gamma) \to L^2(\gamma)$ with a kernel of the form 
\be
\label{take1} 
K(q,p) =\omega_g(q,p) {\bf u}^\top(q) {\bf v}(p),
\ee
acting as follows:
\be
\mathbf K[\varphi](p) = \int_{q\in \gamma} K(q,p) \varphi(q).
\ee
\end{enumerate}
Paralleling the standard IIKS development,  we look for the resolvent operator ${\mathbf R}$ and its kernel in terms of a suitable RHP which the reader can probably already imagine (see Problem \ref{RH:Gamma}, with $T = n \mathscr D$). In particular we are interested in a similar statement regarding the solvability of such a RHP and the non-vanishing of the Fredholm determinant\footnote{We write the Fredholm determinant this way to avoid any issues of traceability of the operator; we observe, however, that the definition yields the exact same series in iterated integrals as the standard Fredholm determinant of a trace-class operator, even if the operator $\mathbf K$ itself may just be of Hilbert--Schmidt class.}  $\tau:= {\det}_2(\Id - \mathbf K){\rm e}^{-\int_\gamma K(p,p)}$. 
\par\vskip 5pt

The above attempt is overly na\"ive and restrictive,  and it misses many of the interesting nuances associated with the theory of vector bundles: indeed, as it will appear with greater clarity later in the paper, the RHP to be solved is indirectly referencing a {\it vector bundle} determined implicitly by the choice of the Cauchy kernel $\omega_g(q,p)$. In the situation described here,   the vector bundle $\mathcal E$ is the degree $ng$ bundle given by the direct sum  $\mathcal O(\mathscr D)\oplus \dots \oplus  \mathcal O(\mathscr D)$, where $\mathcal O(\mathscr D)$ denotes the  line bundle of degree $g$, determined in the standard way by the Picard correspondence between divisors and line bundles. 

However the moduli space of (framed) vector bundles of degree $ng$ is parametrized by $n^2g$ (and not $g$) parameters; a convenient parametrization is  known in terms of {\it Tyurin data}, which we review in Section \ref{Tyurinsec} following the ideas of \cite{BertolaNortonRuzza}. 

Then the main idea is to replace the scalar Cauchy kernel $\omega_g(q,p)$ with an $n\times n$ matrix-valued, {\it non-abelian Cauchy kernel} $C_\infty(q,p)$ defined in terms of the Tyurin data, see Section \ref{sec:CK}. 

One then considers instead of \eqref{take1} the integral operator $\mathbf K:L^2(\gamma) \to L^2(\gamma)$ with kernel 
\be
\label{take2}
K(q,p) \,=\, {\bf u}(q)^\top \,C_\infty(q,p) \,{\bf v}(p).
\ee

For the sake of complete clarity and illustration  let us consider a generic situation  (see \cite[Example~4.5]{BertolaNortonRuzza}). Consider the following data and definitions:
\begin{itemize}
\item $T = t_1+ \dots +t_{ng}$ is a divisor of degree $ng$ consisting of distinct points (none of which on $\gamma$). This is the {\it Tyurin divisor}.
\item $\mathbf h_j\in \C^n $, $j=1,\dots, ng$ are nonzero vectors (defined up to nonzero scalar, i.e., points in $\mathbb C\mathbf P^{n-1}$).
These are the corresponding {\it Tyurin vectors}.
\item Denote by $\omega_1,\dots, \omega_g$ the holomorphic differentials on $\mathcal R$ normalized along a symplectic basis $\lbrace a_j,b_j\rbrace_{j=1}^g$ of the first homology group by $\oint_{a_j} \omega_k = \delta_{jk}$ and by $\omega_{p,\infty}(q)$ the unique third-kind differential in $q$ with simple poles at $q=p,\infty$, with residues $+1, -1$ respectively, and satisfying $\oint_{q\in a_j} \omega_{p,\infty}(q)=0$, $j=1,\dots, g$. 
\item Denote by $\mathbf H= [\mathbf h_1,\dots, \mathbf h_{ng}]\in {\rm Mat}_{n\times ng}(\mathbb C)$, for any differential $\omega$ let $\omega(T):= {\rm diag} (\omega(t_1), \dots, \omega (t_{ng}) )$, and, finally, define the \textit{Brill--Noether--Tyurin matrix} 
\be
\label{BNTsimple}
\mathbb T \,:=\,\Bigl[\omega_1(T) {\bf H}^\top|\cdots |\omega_g(T) {\bf H}^\top\Bigr]\,\in \,{\rm Mat}_{ng\times ng}(\mathbb C)\,.
\ee 
\end{itemize}
Then the non-abelian Cauchy kernel is given by the explicit expression
\bea
\label{Cauchyentries}
\renewcommand*{\arraystretch}{1.2}
\big(C_\infty(q,p)\big)_{ij}=\frac{
\det \le[\begin{array}{c|c|c|c}
\begin{array}{c}
\\
\omega_1( T) \mathbf H^\top
\\
\phantom{j}\end{array}  & \cdots &\begin{array}{c}
\\
\omega_g( T) \mathbf H^\top
\\
\phantom{j}
\end{array}  & 
\omega_{p,\infty} ( T) \mathbf H^\top \mathbf e_j\\
\hline
 \omega_1(q){\mathbf e}_i^\top & \cdots & \omega_g(q) \mathbf e_i^\top & \omega_{p,\infty}(q)\delta_{ij}
\end{array}\ri]
}
{\det \mathbb T},\ \ i,j=1,\dots, n.
\eea
Clearly, the genericity assumption is that $\det \mathbb T\neq 0$, which has the cohomological interpretation as the vanishing of $h^1(\mathcal E)$ (in general, as explained in loc. cit., $h^1(\mathcal E) = {\rm corank}(\mathbb T)$).
\par\vskip 5pt

With these preparations our results can be summarized below.
First of all one considers the following RHP:
\begin{RH}\label{RH:Gammaintro}
Find a sectionally meromorphic ${\rm Mat}_{n\times n}(\C)$-valued function $\Gamma$ on $\mathcal{R}$ satisfying: 
{\bf (i)} $\Gamma$ is meromorphic in $\mathcal{R}\setminus\gamma$;
{\bf (ii)} $\Gamma$ has poles only at $t_j$, which are simple and the coefficient of the polar part of $\Gamma$ at $t_j$ (in any local holomorphic coordinate) is a matrix of rank at most one with row-space generated by ${\bf h}_j^\top$, $j=1,\dots, ng$;
{\bf (iii)} $\Gamma$ admits continuous boundary values $\Gamma_\pm$ along the relative interior of $\gamma$ satisfying $\Gamma_+-\Gamma_-=2\pi\i  \Gamma_- {\bf v}{\bf u}^\top$;
{\bf (iv)} $\Gamma$ has at worst logarithmic singularity at the endpoints of $\gamma$;
{\bf (v)} $\Gamma(\infty)=\1$.
\end{RH}
 
Then the main results of the paper can be summarized in the following umbrella theorem.
\begin{shaded}
\begin{theorem}
\label{theoremintro}~
\begin{enumerate}
\item (Proposition \ref{prop:index}) The operator $\mathbf K$ is Hilbert--Schmidt and the Fredholm index of $\Id -\mathbf K$ vanishes, i.e., $\dim\ker(\Id-\mathbf K)\,=\,\dim\coker(\Id-\mathbf K)$.
\item (Theorem \ref{thm:1}) A solution $\Gamma$ to RHP~\ref{RH:Gammaintro} exists if and only if ${\bf v}\in\Ran(\Id-\mathbf K)\otimes \C^n$;  the solution  exists and is unique if and only if ${\Id}-\mathbf K$ is invertible.
\item (Theorem \ref{thm:2}) When $\Id-\mathbf K$ is invertible, the resolvent operator $\mathbf R$ such that $(\Id-\mathbf K)(\Id  + \mathbf R) = \Id$ is an integral operator with a kernel $R(q,p)$ of the form 
\be
R(q,p) \,=\, {\bf u}(q)^\top\, \Gamma(q)^{-1}\, \wt C_\infty(q,p) \,\Gamma(p)\, {\bf v}(p)\,.
\ee
Here $\wt C_\infty(q,p)$ is the non-abelian Cauchy kernel defined in terms of the Tyurin data of an {\em associated} vector bundle $\wt {\mathcal E}$, described in Section \ref{assbundle}, of degree $ng$ and satisfying $h^1(\wt {\mathcal E})=\dim \ker(\Id-\mathbf K)=\dim \coker(\Id-\mathbf K)=0$.
\item (Theorem \ref{thm:FayMalgrange}) Defining the Fredholm determinant 
\be
\label{deftau}
\tau \,:=\, {\det}_2(\Id - \mathbf K)\,{\rm e}^{-\int_\gamma K(p,p)},
\ee
we have the variational formula
\bea
\label{varform}
\delta\ln\tau\,&=\,\frac1{2\pi\i}\int_\gamma\tr\Bigl(\bigl(\Gamma^{-1}_-\,\d \Gamma_- \,-\, \Gamma^{-1}_-\wt A \Gamma_-\bigr)\,\delta J\,J^{-1}\Bigr)\cr
&\qquad +\,\sum_{j}\res{t_j}\tr\Bigl(\bigl(\Gamma^{-1}\,\d \Gamma \,-\, \Gamma^{-1}\wt A \Gamma\,+\,A\bigr)\,\delta G_j\,G_j^{-1}\Bigr)\cr
&\qquad +\,\int_{\gamma}\delta\bigl({\bf u}^\top\,\d {\bf v}\bigr)\,+\,\frac 1{4\pi\i }\int_\gamma\tr\Bigl(\d J\,J^{-1}\,\delta J\,J^{-1}\Bigr)\,.
\eea
Here $J:= \1 + 2\pi\i {\bf v} {\bf u}^\top$, $A$ and $\wt A$ are the affine connections defined by the respective Cauchy kernels $C_\infty, \wt C_\infty$ as defined in Section \ref{fayconnection}. Moreover $G_j$ are the local matrix transition functions of the vector bundle $\mathcal E$ near the Tyurin point $t_j$,  which, in this generic case can be taken without loss of generality to be 
\be
G_j(p)  =  (\zeta_j(p) +1)\1 -  {\bf f}_j{\bf h}_j^\top,\ \ \ {\bf h}_j^\top {\bf f}_j = 1, 
\ \ \ G_j(p)^{-1}  =  \frac 1{1+\zeta_j(p)} \le( \1 +  \frac 1{\zeta_j(p)} {\bf f}_j{\bf h}_j^\top\ri)
\ee
where $\zeta_j$ is a local coordinate near $t_j$, $\zeta_j(t_j)=0$, and the vectors ${\bf f}_j$ are arbitrarily chosen subject to the above constraint (the formula does not depend on the specific choice).
In general, if the moduli of $\mathcal E$ are kept fixed and the variations only involve the input vectors ${\bf u}, {\bf v}$ then the second line in \eqref{varform} is zero, see Remark \ref{remnomoduli}
\end{enumerate}
\end{theorem}
\end{shaded}
We have defined the Fredholm determinant as in \eqref{deftau} because when  $\mathbf K$ is known to be of trace class, then this definition is the standard Fredholm determinant. We elect to present it this way because in general $\mathbf K$ is only Hilbert--Schmidt and  with smooth kernel, so that both factors make perfect sense.

Part $2$ differs from the genus zero case, as pointed out later as well, since in that case the existence automatically  implies uniqueness, while in this case one may have existence but not uniqueness.
Part $4$ of Theorem \ref{theoremintro} is the higher genus counterpart of Theorem 2.1 in \cite{BertolaCafassoTransition}.

\subsection*{Motivations}
The main impetus comes from the general program of extending the many facets of the Riemann--Hilbert method on a higher genus Riemann surface. This program of one of the authors includes the definition of a generalized Pad\'e\ problem \cite{BertoPade, BertoOPell} in higher genus, something that generalizes the notion of orthogonal polynomials, substituting them with suitable meromorphic functions over $\mathcal R$. 
In special situations (over curves with antiholomorphic involutions and special symmetries) these orthogonal functions can be used to construct positive  kernels over real ovals  and can be cast as integrable kernels in this sense. 

Thus, in that context, the Fredholm determinants represent gap probabilities (or, if multiplied by a scalar, the generating functions of occupation numbers) of a determinantal point field defined over a curve in a Riemann surface. This idea has not yet been exploited and we plan to  explore it in a forthcoming publication. 

A second motivation is in relation to Conformal Field Theory on Riemann surfaces, which we  briefly sketch here.
In a recent preprint, Q.~Hao and A.~Neitzke~\cite{Neitzke} have put forward a nonabelianization map for conformal blocks on a Riemann surface $\mathcal R$  starting from Heisenberg conformal blocks on a branched double cover $\wt {\mathcal R}$. The non-abelianization map involves  an integral operator defined as a suitable pull-back of the Szeg\"o kernel of the double cover on the base surface $\mathcal R$ and  then the de-abelianization map can be rephrased as finding the resolvent operator of the corresponding integral operator on the so-called {\it spectral network}. There is a way to recast all this procedure as the computation of the resolvent of an integrable operator in precisely the sense of this paper. We do not pursue this connection  here, except for saying that the core idea of \cite{Neitzke} is very closely related to the old notion of holonomic Quantum Field Theory of the Japanese school in the late seventies, see for example  \cite{Holo}, a notion that originated the connection with isomonodromic deformations.

\subsection*{Commutators}
To conclude this introduction we comment on the commutator of our newly defined integrable kernels with multiplication operators. 
Integrable kernels on contours in the complex plane have the  property that the commutator with the operator of multiplication by the complex variable $z$ yields a finite-rank operator; the reader may wonder if this defining property extends, and in which way, to our higher genus setting. 

Let $f: \mathcal R\to \mathbb C\mathbf P^1$ be any meromorphic function, and $\mathscr D_f$ its divisor of poles.
The kernel of the commutator of the integral operator with the multiplication by $f$ is 
\be
\bigl( f(q)-f(p)\bigr)\, K(q,p)  \,=\, {\bf u}(q)^\top\, C_\infty(q,p) \,\bigl(f(q)-f(p) \bigr) \,{\bf v}(p). 
\ee
Thus it is enough to check that $C_\infty(q,p) \bigl(f(q)-f(p) \bigr)$ is of finite rank. 
To verify this it is sufficient to note that, as a function of $p$ this is a holomorphic section of $\mathcal E(\mathscr D_f - \infty)$ and, with respect to $q$, a holomorphic section of $\mathcal E^\vee(\mathcal K+\mathscr D_f+\infty)$, and that the spaces of holomorphic sections of these bundles are finite dimensional. 

The parallel with the genus-zero case is closer if we choose  the unique (in generic situation and up to scalar multiple and additive constant) non-constant function, $X(p)$, with a single pole at $\infty$ of degree $g+1$. Then 
\be
\big(X(q)-X(p) \big)C_\infty(q,p)  = \sum_{\ell,m=1}^{n(g+1)} {\boldsymbol \omega}_\ell(q) G_{\ell,m} {\boldsymbol \sigma}_m^\top(p)
\ee
where $\{ {\boldsymbol \omega}_\ell\}_{\ell=1}^{n(g+1)}$ are a basis for $H^0(\mathcal E^\vee(\mathcal K+(g+2)\infty))$ and $\{ {\boldsymbol \sigma}_\ell\}_{\ell=1}^{n(g+1)}$ are a basis for $H^0(\mathcal E(g\infty))$ and $G$ is a  uniquely determined  matrix.
Moreover the above implies
\be
\d X(p)\1 = \sum_{\ell,m=1}^{n(g+1)}  {\boldsymbol \omega}_\ell(p)G_{\ell,m} {\boldsymbol \sigma}_m^\top(p).
\ee

\subsection*{Acknowledgments}

M.B. completed part of the work during his tenure as Royal Society Wolfson Visiting Fellow (RSWVF/R2/242024) at the School of Mathematics at the University of Bristol. The work was supported in part by the Natural Sciences and Engineering Research Council of Canada (NSERC) grant RGPIN-2023-04747.

G.R. acknowledges the support of the Center for Mathematical Studies of the Faculty of Sciences of the University of Lisbon (FCT – Portuguese national funding, UID/04561/2025).

\subsection*{Data availability statement}
Data sharing not applicable to this article as no datasets were generated or analyzed during the current study.

\subsection*{Statement on the use of artificial intelligence}
AI tools used for proofreading only. 

\section{Tyurin parametrization and matrix Cauchy kernels}
\label{Tyurinsec}

\subsection{Tyurin parametrization of vector bundles}\label{sec:TP}
In this section we recall the construction,  originally due to A.~Tyurin \cite{Tyurin1, Tyurin2}, of a convenient parametrization of the moduli space of vector bundles. For our practical purposes we need an operational presentation of vector bundles in such a way as to allow explicit computations. We assume a certain familiarity with the main objects and general theorems, but we will introduce the Tyurin parameters in a self-contained way. 

Let $\mathcal{R}$ be a smooth compact Riemann surface of genus $g$ with  $\infty\in \mathcal R$  an arbitrarily chosen point, and  $\pi:\mathcal{E}\to \mathcal{R}$  a holomorphic vector bundle of rank $n$ and degree $\deg(\mathcal{E})=ng$.
By the Riemann--Roch theorem,
\be
h^0(\mathcal{E})\,=\, \deg(\mathcal{E})\,-\,n(g-1)\,+\,h^1(\mathcal{E}) \,=\,n+h^1(\mathcal{E}) \,\geq\,n\,,
\ee
and so there exist at least $n$ holomorphic global sections of $\mathcal{E}$.
Moreover, generically we have $h^1(\mathcal{E})=0$.

If there exist $n$ holomorphic global sections $s_1,\dots,s_n$ of $\mathcal{E}$ such that $s_i(\infty)$ span the fiber $\pi^{-1}(\infty)$, the sheaf of holomorphic sections of $\mathcal{E}$ can be described quite explicitly as follows.
When such an ordered $n$-tuple of sections $s_i$ is fixed we say that $\mathcal E$ is \textit{framed} at $\infty$.

Let $T=\sum_{j}n_jt_j$ be the divisor in $\mathcal{R}$ of (zeros of) the holomorphic section $s_1\wedge\cdots\wedge s_n$ of the determinant line bundle ${\bigwedge}^{n} \mathcal{E}$ on $\mathcal{R}$.
The divisor $T$ has degree $\sum_jn_j=\deg(\mathcal{E})=ng$.
We call $T$ the \textit{Tyurin divisor}.

Fix open neighborhoods $\mathcal{U}_j\subset \mathcal{R}$ such that $\mathcal{U}_j$ is a contractible neighborhood of $t_j$, $\mathcal{U}_j\cap \mathcal{U}_{j'}=\emptyset$ for all $j\not=j'$, and $\infty\not\in \mathcal{U}_j$ for all $j$ (for example, one may take $\mathcal{U}_j$ to be a small coordinate disk around $t_j$).
Fix trivializations $\phi_j:\pi^{-1}(\mathcal{U}_j)\to \mathcal{U}_j \times\C^n$ of $\mathcal{E}$ over $\mathcal{U}_j$ and define a trivialization $\phi_0:\pi^{-1}(\mathcal{U}_0)\to \mathcal{U}_0\times\C^n$ of $\mathcal{E}$ over $\mathcal{U}_0=\mathcal{R}\setminus\mathrm{Supp}(T)$ by using the sections $s_1,\dots,s_n$ as a frame.
Namely, any $p\in\pi^{-1}(\mathcal{U}_0)$ is uniquely written as $\sum_{k=1}^nv_ks_k(\pi(p))$ for some $v=(v_1,\dots,v_n)^\top\in\C^n$ and we set $\phi_0(p)=(\pi(p),v)$.
There exist holomorphic functions $g_{kl}^{[j]}:\mathcal{U}_j\to \C$ ($k,l=1,\dots,n$) defined by\footnote{We denote the vectors of the canonical basis of $\C^n$ by ${\bf e}_l=(0,\dots,1,\dots,0)^\top$.} $\phi_j\bigl(s_k(p)\bigr)=\bigl(p,\sum_{l=1}^ng_{kl}^{[j]}(p){\bf e}_l\bigr)$.
The determinant $\det\bigl(g_{kl}^{[j]}(p)\bigr)_{k,l=1}^n$ vanishes at $p=t_j$ only, with vanishing order $n_j$, and the restrictions of $g_{kl}^{[j]}$ to $\mathcal{U}_j\cap \mathcal{U}_0=\mathcal{U}_j\setminus\lbrace t_j\rbrace$ are the transition functions of $\mathcal{E}$ with respect to these trivializations.

By construction, these transition functions extend analytically to a full neighborhood of $t_j$ (namely, $\mathcal{U}_j$) and therefore we can identify the sheaf of holomorphic sections of $\mathcal{E}$ with the sheaf of meromorphic vector functions ${\bf f}=(f_1,\dots,f_n)^\top$ on $\mathcal{R}$ such that $\div (f_k)\geq -T$ and such that $\sum_{k=1}^nf_k(p)g_{kl}^{[j]}(p)$ has a removable singularity at $p=t_j$.

Moreover, the germs $G_j$ of the analytic matrix-valued function $(g_{kl}^{[j]})$ at $t_j$, considered up to right multiplication by $\mathrm{GL}(n,\C)$-valued holomorphic germs at $t_j$,   provide moduli, which we call \textit{Tyurin data}, on the moduli space of holomorphic vector bundles over $\mathcal R$ of rank $n$ and degree $ng$ framed at $\infty$.
\begin{example}
If $T=t_1+\dots+t_{ng}$ for $ng$ distinct points $t_j$, the Tyurin coordinates consist of the $ng$ points $t_j\in \mathcal{R}$ (\textit{Tyurin points}) and of a point $[{\bf h}_j]\in\mathbb C\mathbf P^{n-1}$ for each $j=1,\dots,ng$ (\textit{Tyurin vectors}), where ${\bf h}_j\in\C^n\setminus\lbrace 0\rbrace$ generates the left null-space of $G_j(t_j)$, namely, ${\bf h}_j^\top G_j(t_j)=0$.
\end{example}
This parametrization is due to A.~Tyurin \cite{Tyurin1,Tyurin2} and was notably used by I.~Krichever~\cite{Krichever1,Krichever2}.
For more details, we direct the reader to this literature and, for a review also dealing explicitly with the case of coalescing Tyurin points, to~\cite{BertolaNortonRuzza}.

\begin{remark}
\label{rem:Birkhoff}
When $\mathcal{R}=\mathbb C\mathbf P^1$ has genus $g=0$, it follows from the Birkhoff--Grothendieck theorem that a vector bundle~$\mathcal{E}$ on~$\mathcal{R}$ of degree~$0$ is framed at~$\infty$ if and only if it is trivial.
\end{remark}

\subsection{Matrix Cauchy kernels}\label{sec:CK}

Under the assumption that $h^1(\mathcal{E})=0$, the \textit{matrix Cauchy kernel} was associated to this data in~\cite{BertolaNortonRuzza}, as we now recall.
It is denoted $C_\infty(q,p)$ and it is an $n\times n$ matrix-valued meromorphic differential of $q\in \mathcal{R}$ and a meromorphic function of $p\in \mathcal{R}$ uniquely characterized by the following conditions:
\begin{itemize}
\item as a differential of $q$, $\div \bigl(C_\infty(\cdot,p)\bigr)\geq -\infty-p$ and $G_j(q)^{-1} C_\infty(q,p)$ is holomorphic at $q=t_j$ for all $p\in \mathcal{R}\setminus\mathrm{Supp}(T)$;
\item as a function of $p$, $\div \bigl(C_\infty(q,\cdot)\bigr)\geq \infty-q-T$ and $C_\infty(q,p)G_j(p)$ is holomorphic at $p=t_j$ for all $q\in \mathcal{R}$;
\item as a differential of $q$, the residue at $q=p$ of $C_\infty(q,p)$ is the $n\times n$ identity matrix $\1 $.
\end{itemize}

When $h^1(\mathcal{E})>0$, the matrix Cauchy kernel as defined does not exist; as a function of the Tyurin coordinates it develops a pole on the locus $h^1(\mathcal{E})>0$.

Since $C_\infty(q,p)$, as a differential in $q$, has poles only at $p,\infty$, we have
\be
\res{q=\infty}C_\infty(q,p)\,=\,-\res{q=p}C_\infty(q,p) \,= \,-\1 \,.
\ee

\begin{remark}
For fixed $q\in \mathcal{R}$, the rows of $C_\infty(q,\cdot)$ are holomorphic sections of $\mathcal{E}(q-\infty)$, and for fixed $p\in \mathcal{R}\setminus \mathrm{Supp}(T)$ the columns of $C_\infty(\cdot,p)$ are sections of $\mathcal{E}^\vee\otimes \mathcal K(\infty+p)$, where $\mathcal{E}^\vee$ is the dual vector bundle of $\mathcal{E}$ and $\mathcal{K}$ is the canonical line bundle of $\mathcal{R}$.
Therefore, more abstractly, the matrix Cauchy kernel can be viewed as a holomorphic section of $\Bigl(\bigl(\mathcal{E}^\vee\otimes \mathcal{K}(\infty)\bigr)\boxtimes \mathcal{E}(-\infty) \Bigr)(\Delta)$ over $\mathcal{R}\times \mathcal{R}$, where $\Delta$ is the diagonal divisor in $\mathcal{R}\times \mathcal{R}$.
\end{remark}

\begin{remark}
A vector bundle $\mathcal{E}$ framed at $\infty$ and satisfying $h^1(\mathcal{E})=0$ is necessarily semistable. (Cf.~\cite[Remark~3.5]{BertolaNortonRuzza}.)
\end{remark}

\begin{example}
\label{example:CauchyKernel}
When $g=0$, namely, $\mathcal{R}=\mathbb C \mathbf P^1$, $\mathcal{E}$ is necessarily trivial (cf.~Remark~\ref{rem:Birkhoff}) and $C_\infty(z,w)=\frac{\d z}{z-w}\1 $ is the standard Cauchy kernel times the identity matrix.

When $g=1$, namely $\mathcal R=\frac\C{\Z\oplus \tau\Z}$ (for some $\tau\in\mathbb C$ with $\mathrm{Im}\,\tau>0$) and $\infty=[0]\in\mathcal R$, assuming the Tyurin divisor $T=t_1+\cdots+t_n$ is simple $(t_i\not=t_j$ for $i\not=j$) and $[{\bf h}_1],\dots,[{\bf h}_n]\in\C \mathbf P^{n-1}$ are the Tyurin vectors, then ${ h}^1(\mathcal E)>0$ if and only if ${\bf h}_1\wedge\cdots\wedge {\bf h}_n=0$.
Hence, if $h^1(\mathcal E)=0$, ${\bf H}=({\bf h}_1|\cdots|{\bf h}_n)^\top\in\mathrm{GL}_n(\C)$ and
\be
C_\infty(z,w)\,=\,{\bf H}^{-1}\,\mathrm{diag}\Bigl(\lambda_1,\cdots,\lambda_n\Bigr)\,{\bf H}\,\d z\,,\quad
\lambda_j\,=\,\frac{\theta'_1(0)}{\theta_1(t_j)}\frac{\theta_1(z-t_j)\,\theta_1(w)\,\theta_1(z+t_j-w)}{\theta_1(w-t_j)\,\theta_1(z-w)\,\theta_1(z)}\,,
\ee
$\theta_1(z)$ being the Jacobi theta function (with modulus $\tau$) satisfying $\theta_1(z+1)=-\theta_1(z)$ and $\theta_1(z+\tau)=-\e^{-\pi \i\tau-2\pi\i z}\theta_1(z)$.

In higher genus, at least in the generic case detailed in the Introduction, the matrix Cauchy kernel may be given by~\eqref{Cauchyentries}.
For more details we refer to~\cite{BertolaNortonRuzza}.
\end{example}

\subsection{Fay connection}

\label{fayconnection}
Let $\zeta:\mathcal U\to \C$ be a local holomorphic coordinate on the open set $\mathcal U\subset \mathcal{R}$ and let $C_{\infty,\zeta}$ be the coordinate representation of the matrix Cauchy kernel $C_\infty(q,p)$, namely, $C_{\infty,\zeta}$ is the ${\rm Mat}_{n\times n}(\C)$-valued meromorphic function on $\zeta(\mathcal U)\times \zeta(\mathcal U)$ satisfying
\be 
C_\infty(q,p)\,=\,C_{\infty,\zeta}\bigl(\zeta(q),\zeta(p)\bigr)\,\d \zeta(q)\,.
\ee
Let us also define the matrix-valued meromorphic function $A_\zeta$ on $\zeta(\mathcal U)$ according to
\be
\label{eq:defA}
A_\zeta(z)\,=\,\lim_{w\to z} \biggl(C_{\infty,\zeta}(z,w)-\frac{\1 }{z-w}\biggr)\,.
\ee
Let $\eta:\mathcal U\to\C$ be another local holomorphic coordinate on $\mathcal U$ and let $f=\eta\circ \zeta^{-1}:\zeta(\mathcal U)\to\eta(\mathcal U)$ be the change of coordinate.
As $w\to z\in\zeta(\mathcal U)$, we have
\be
\frac 1{z-w}\,=\,\frac{f'(z)}{f(z)-f(w)}\,-\,\frac 12\frac{f''(z)}{f'(z)}\,+\,\mathcal O(w-z)
\ee
which implies that
\be
\label{eq:Atransf}
A_\zeta(z)\,=\,A_\eta(f(z))f'(z)\,+\,\frac  12\frac{f''(z)}{f'(z)}\1 \,.
\ee

If we fix a nonspecial effective divisor $D$ of degree $g$ on $\mathcal{R}$, with $\infty\not\in\mathrm{Supp}(D)$, there is exactly one (up to a nonzero multiplicative constant) half-differential $h_D$ with $(h_D)\geq D-\infty$ and $\mathrm U(1)$-multiplier system (see~\cite{FayTheta}).
In particular, if $\zeta:\mathcal U\to\C$ is a local holomorphic coordinate on $\mathcal{R}$, we define $h_{D,\zeta}$ by
\be
h_D(p)\,=\,h_{D,\zeta}(\zeta(p))\,\bigl(\d \zeta(p)\bigr)^{1/2}
\ee
and if $\eta:\mathcal U\to\C$ is another local holomorphic coordinate on $\mathcal U$, with change of coordinate $f=\eta\circ \zeta^{-1}:\zeta(\mathcal U)\to\eta(\mathcal U)$, we have $h_{D,\zeta}(z)\,=\,h_{D,\eta}(f(z))\bigl(f'(z)\bigr)^{1/2}$ and so
\be
\frac{h_{D,\zeta}'(z)}{h_{D,\zeta}(z)}\,=\,\frac{h_{D,\eta}'(f(z))}{h_{D,\eta}(f(z))}\,f'(z)\,+\,\frac 12\frac{f''(z)}{f'(z)}\,.
\ee
Thus, there is a well-defined (meromorphic) connection given in each local holomorphic coordinate $\zeta:\mathcal U\to \C$ by
\be
\d\,-\,A_\zeta\,\d\zeta\,+\,\d \ln h_{D,\zeta}\,.
\ee
We call it \textit{Fay connection} and denote it by $\nabla_D$.
In fact, $\nabla_D$ defines a holomorphic connection on $\mathcal E^\vee\otimes\mathcal O(D)$ (cf.~\cite{BertolaNortonRuzza}).

\section{Integrable operators in higher genus}

\subsection{Generalities}

Let $\gamma$ be a smoothly embedded  curve in $\mathcal{R}$, or a finite disjoint union thereof, and assume $\infty\not\in\gamma$.
Since Riemannian metrics on $\mathcal{R}$ induce equivalent $L^p$-norms on $L^p(\gamma)$, one can define the Banach spaces $L^p(\gamma)$ ($1\leq p\leq \infty$).

Fix a vector bundle $\mathcal{E}$ on $\mathcal{R}$ of rank $n$ and degree $ng$ framed at $\infty$, as discussed in the previous section, and let $C_\infty(q,p)$ be the corresponding matrix Cauchy kernel.
We assume that the Tyurin divisor does not meet $\gamma$, namely, $\mathrm{Supp}(T)\cap\gamma=\emptyset$.

Let  ${\bf u},{\bf v}:\gamma\to\C^n$ be vector-valued functions on $\gamma$  satisfying 
\be
{\bf u}^\top(p){\bf  v}(p) =0, \ \ \forall p\in \gamma.
\label{nonsing}
\ee
 We consider the linear operator $\mathbf K$ on $L^2(\gamma)$ defined by
\be
\mathbf K[\phi](p)\,=\,\int_{q\in\gamma} \phi(q)\,{\bf u}(q)^\top\, C_\infty(q,p)\,{\bf v}(p)\,,\qquad \phi\in L^2(\gamma)\,.
\ee
We call such a linear operator \emph{integrable} of rank $n$ (in genus $g$), as it reduces to an IIKS integrable operator~\cite{ItsIzerginKorepinSlavnov} when $g=0$ (cf.~Remark~\ref{rem:Birkhoff} and Example~\ref{example:CauchyKernel}).

We will not seek  minimal regularity assumptions for the vectors ${\bf u}, {\bf v}$ and instead postulate with latitude that each is locally analytic near any point of $\gamma$, and overall bounded (also at the endpoints, if any).

\begin{proposition}\label{prop:index}
The operator $\mathbf K$ is Hilbert--Schmidt and the Fredholm index of $\Id -\mathbf K$ vanishes:
\be
\dim\ker(\Id -\mathbf K)\,=\,\dim\coker(\Id -\mathbf K)\,.
\ee
\end{proposition}
\noindent{\bf Proof.} 
The kernel of $\mathbf K$ is a continuous function on the compact set $\gamma\times\gamma$ and so $\mathbf K$ is Hilbert--Schmidt and also compact.
The second assertion follows from the fact that  $\Id -\lambda\mathbf K$ is a continuous path of Fredholm operators for $\lambda\in[0,1]$, the fact that the Fredholm index is constant along continuous paths of Fredholm operators, and the fact that the Fredholm index of the identity $\Id $ is $0$.
\QED

\subsection{Riemann--Hilbert problem}

We start by relating the non-injectivity of the operator $\Id -\mathbf K$ with the solvability of a vector homogeneous RHP.

As in Section~\ref{sec:TP}, let $T=\sum_jn_jt_j$ be the Tyurin divisor and $G_j$ be a germ of analytic matrix-valued functions defining the transition functions of the vector bundle $\mathcal{E}$.

\begin{RH}\label{RH:m}
Find a meromorphic function ${\bf m}:\mathcal{R}\setminus \gamma \to \C^n$ (as column vector) satisfying:
\begin{itemize}
\item ${\bf m}$ is meromorphic in $\mathcal{R}\setminus\gamma$;
\item ${\bf m}$ has poles only at $t_j\in\mathrm{Supp}(T)$ and ${\bf m}^\top G_j$ has a removable singularity at $t_j$;
\item ${\bf m}$ has continuous boundary values ${\bf m}_\pm$ at any point of the relative interior of $\gamma$, and they  satisfy ${\bf m}_+^\top-{\bf m}_-^\top=2\pi\i  {\bf m}_-^\top {\bf v}{\bf u}^\top$;
\item near any endpoint of components of $\gamma$ the entries of $\mathbf m$ have at worst logarithmic singularities;
\item ${\bf m}(\infty)=\bf 0$.
\end{itemize}
\end{RH}

\begin{example}
\label{example:RHPmsimple}
When $T=t_1+\cdots+t_{ng}$ with $t_i\not=t_j$ for all $i\not=j$, denoting by $[{\bf h}_j]\in\C \mathbf P^{n-1}$ the Tyurin vectors (namely, ${\bf h}_j^\top G_j(t_j)=0$), the second condition in RHP~\ref{RH:m} can be equivalently stated as: ${\bf m}$ has poles only at $t_j\in\mathrm{Supp}(T)$ which are simple and such that the coefficient of the polar part of ${\bf m}$ at $t_j$ (in any local holomorphic coordinate) is a scalar multiple of ${\bf h}_j$.
\end{example}

Denote by  $\mathscr M$  the vector space of solutions to RHP~\ref{RH:m}.
Observe that if ${\bf m}\in\mathscr M$, we have ${\bf m}_+^\top {\bf v}={\bf m}_-^\top {\bf v}$ along $\gamma$ because of the orthogonality assumption \eqref{nonsing}.
Thus we will write ${\bf m}^\top {\bf v}$ omitting the inessential boundary value.

\begin{proposition}\label{prop:ker}
The correspondence
\be
\ker(\Id - \mathbf K)  \ni \phi \,\mapsto \,{\bf m}\in \mathscr M \qquad \text{where} \quad 
{\bf m}(p)^\top\,=\,\int_{q\in\gamma}\phi(q)\,{\bf u}(q)^\top\, C_\infty(q,p)
\ee
establishes a linear isomorphism $\ker(\Id-\mathbf K)\to \mathscr M$ whose inverse is the correspondence $\mathscr M\to\ker(\Id-\mathbf K)$ given by
\be
{\bf m} \,\mapsto \,\phi\,=\,{\bf m}^\top {\bf v}\,.
\ee
\end{proposition}
\noindent\noindent{\bf Proof.} 
Let $\phi\in\ker(\Id -\mathbf K)$ and define  ${\bf m}(p)^\top=\int_{q\in\gamma}\phi(q){\bf u}(q)^\top C_\infty(q,p)$. Then
\be
\label{eq:phi=mv}
\phi(p)\,=\,\mathbf K[\phi](p)\,=\,\int_{q\in\gamma}\phi(q){\bf u}(q)^\top C_\infty(q,p){\bf v}(p)\,=\,{\bf m}(p)^\top {\bf v}(p)\,.
\ee
The properties of the matrix Cauchy kernel $C_\infty(q,p)$ (in particular, the identity $\res{q=p}C_\infty(q,p)=\1 $) and the Sokhotski--Plemelj formula, imply
\be
{\bf m}(p_+)^\top\,-\,{\bf m}(p_-)^\top\,=\,2\pi\i  \,\phi(p)\,{\bf u}(p)^\top\,=\,2\pi\i \,{\bf m}(p)^\top\,{\bf v}(p)\,{\bf u}(p)^\top\,.
\ee
Since $C_\infty(q,p)G_j(p)$ is analytic at each Tyurin point $p=t_j$ and has a zero at the normalization point  $p=\infty$,  it follows that ${\bf m}\in\mathscr M$ solves the RHP \ref{RH:m}. 

Conversely, let ${\bf m}\in\mathscr M$ be a solution to the RHP \ref{RH:m}, and define $\phi={\bf m}^\top {\bf v}$.
By the Cauchy theorem,
\be
\label{eq:mv=Kphi}
\begin{aligned}
\int_{q\in\gamma}{\bf m}(q)^\top{\bf v}(q){\bf u}(q)^\top C_\infty(q,p)\,
&=\,\frac 1{2\pi\i }\int_{q\in\gamma}\Bigl({\bf m}(q_+)^\top-{\bf m}(q_-)^\top\Bigr) C_\infty(q,p)
\\
&=\,\res{q=\infty}{\bf m}(q)^\top C_\infty(q,p)\,+\,\res{q=p}{\bf m}(q)^\top C_\infty(q,p)\,+\,\sum_{j}\res{q=t_j}{\bf m}(q)^\top C_\infty(q,p)
\\
& =\,{\bf m}(p)^\top\,.
\end{aligned}
\ee
Here, we used the following identities
\be
\begin{aligned}
\res{q=\infty}{\bf m}(q)^\top C_\infty(q,p)\,&=\,{\bf 0}\,,
\\
\res{q=p}{\bf m}(q)^\top C_\infty(q,p)\,&=\,{\bf m}(p)^\top\,,
\\
\res{q=t_j}{\bf m}(q)^\top C_\infty(q,p)\,&=\,\res{q=t_j}\Bigl({\bf m}(q)^\top G_j(q)\Bigr)\,\Bigl(G_j(q)^{-1}C_\infty(q,p)\Bigr)\,=\,{\bf 0}\,,
\end{aligned}
\ee
which stem from the fact that ${\bf m}(\infty)$ vanishes, that both  ${\bf m}(q)^\top G_j(q)$ and $G_j^{-1}(q)C_\infty(q,p)$ are analytic at $q=t_j$, and that $\res{q=p}C_\infty(q,p)=\1 $.
This implies that $\phi\in\ker(\Id-\mathbf K)$, because
\be
\mathbf K[\phi](p)\,=\,\int_{q\in\gamma}{\bf m}^\top(q){\bf v}(q){\bf u}(q)^\top C_\infty(q,p){\bf v}(p)\,=\,{\bf m}(p)^\top {\bf v}(p) \,=\,\phi(p)\,.
\ee

Finally, the relations~\eqref{eq:phi=mv} and \eqref{eq:mv=Kphi} show that the correspondences $\phi\mapsto {\bf m}$ and ${\bf m}\mapsto \phi$ in the statement are inverse to each other.
\QED

Generalizing the theory of integrable operators in genus $0$, we now introduce a (matrix) non-homogeneous RHP.

\begin{RH}\label{RH:Gamma}
Find a meromorphic function $\Gamma:\mathcal{R}\setminus \gamma \to {\rm Mat}_{n\times n}(\C)$ satisfying:
\begin{itemize}
\item $\Gamma$ is meromorphic in $\mathcal{R}\setminus\gamma$;
\item $\Gamma$ has poles only at $t_j\in\Supp(T)$ and $\Gamma G_j$ has a removable singularity at $t_j$;
\item $\Gamma$ admits continuous boundary values $\Gamma_\pm$ along the relative interior of $\gamma$ satisfying $\Gamma_+-\Gamma_-=2\pi\i  \Gamma_- {\bf v}{\bf u}^\top$, or, equivalently 
\be
\label{jump}
\Gamma(p_+) \,=\, \Gamma(p_-)\, J(p), \quad p\in \gamma^\circ,  \qquad J(p)\,:=\, \1 + 2\pi \i  {\bf v}(p){\bf u}(p)^\top\,;
\ee
\item near any endpoint of components of $\gamma$ the entries of $\Gamma$ have at worst logarithmic singularities;
\item $\Gamma(\infty)=\1$.
\end{itemize}
\end{RH}

Similarly as before, we have $\Gamma_+ {\bf v}=\Gamma_- {\bf v}$ along $\gamma$, and hence we will write $\Gamma {\bf v}$ omitting the inessential boundary value.

\begin{example}
In the generic situation of Example~\ref{example:RHPmsimple}, the second condition in the RHP~\ref{RH:Gamma} can be equivalently stated as: $\Gamma$ has poles only at $t_j\in\mathrm{Supp}(T)$ which are simple and such that the coefficient of the polar part of $\Gamma$ at $t_j$ (in any local holomorphic coordinate) is a matrix of rank at most one with row-space generated by ${\bf h}_j^\top$.
\end{example}

\begin{shaded}
\begin{theorem}\label{thm:1}~
\begin{enumerate}[leftmargin=*]
\item A solution $\Gamma$ to RHP~\ref{RH:Gamma} exists if and only if ${\bf v}\in\Ran(\Id-\mathbf K)\otimes \C^n$.
More precisely, if ${\bf v} =(\Id-\mathbf K){\bf V}$,
\be
\label{eq:GammaFromV}
\Gamma(p)\,=\,\1 \,+\,\int_{q\in\gamma}{\bf V}(q)\,{\bf u}(q)^\top\, C_\infty(q,p)
\ee
is a solution to RHP~\ref{RH:Gamma} and, conversely, every solution $\Gamma$ satisfies
\be
{\bf v}\,=\,(\Id-\mathbf K)[\Gamma {\bf v}],
\ee
and hence ${\bf v}\in\Ran(\Id-\mathbf K)\otimes \C^n$.

\item The solution $\Gamma$ to RHP~\ref{RH:Gamma} exists and is unique if and only if $\Id-\mathbf K$ is invertible.
\end{enumerate}
\end{theorem}
\end{shaded}
Before entering into the proof, it is appropriate to highlight here the significant difference of this theorem when spelt out in a higher genus situation. Indeed, in the  genus $0$ case there are no Tyurin points and   a standard argument proves  that if a solution $\Gamma$ exists, then it is automatically unique. This common argument goes as follows:
\begin{enumerate}
\item [-]
since the determinant of the jump matrices is one, the determinant of any solution to the RHP \ref{RH:Gamma} extends to an entire and bounded function   on $\C $  that tends to $1$ at the normalization point ($\infty$) hence it is identically $1$;
\item [-] if $\Gamma_{1,2}$ are two solutions of the same RHP,  the ratio $R=\Gamma_1\Gamma_2^{-1}$  also extends to an entire matrix-valued function 
so that  $R=\1 $, identically, by Liouville's theorem applied to each entry.
\end{enumerate}
In other words, in genus zero the existence goes hand in hand with the uniqueness, whereas in higher genus the two are independent and  the above argument fails at the first step.
Thus, a new phenomenon  emerges in positive genus, as it may happen that $\Gamma$ exists but fails to be unique.
We will explain in the next section that the obstruction to invertibility of $\Id-\mathbf K$, when $\Gamma$ exists but fails to be unique, is the non-vanishing of $h^1(\wt{ \mathcal E})$, where $\wt{\mathcal E}$ is an associated framed vector bundle.
\\[2pt]

\noindent{\bf Proof of Theorem \ref{thm:1}.} 
If ${\bf v}\in\Ran(\Id-\mathbf K)\otimes \C^n$ there exists ${\bf V}\in L^2(\gamma)\otimes \C^n$ such that $(\Id-\mathbf K)[{\bf V}]={\bf v}$, which means that
\be
{\bf v}(p)\,=\,{\bf V}(p)\,-\,\int_{q\in\gamma}{\bf V}(q)\,{\bf u}(q)^\top \,C_\infty(q,p)\,{\bf v}(p)\,.
\ee
Therefore, $\Gamma(p)$ defined in~\eqref{eq:GammaFromV} satisfies ${\bf V}=\Gamma {\bf v}$. 
It follows that $\Gamma$ solves RHP~\ref{RH:Gamma}, because, by the Sokhotski--Plemelj formula, we have
\be
\Gamma(p_+)\,-\,\Gamma(p_-)\,=\,2\pi\i \, {\bf V}(p)\,{\bf u}(p)^\top \,=\,2\pi\i \,\Gamma(p)\,{\bf v}(p)\,{\bf u}(p)^\top
\ee
and the other conditions in RHP~\ref{RH:Gamma} are promptly verified.

Conversely, assume that $\Gamma$ is a solution to RHP~\ref{RH:Gamma}.
Then, by the Cauchy theorem,
\be
\begin{aligned}
(\Id-\mathbf K)[\Gamma v](p)\,&=\,\Gamma(p){\bf v}(p)\,-\,\int_{q\in\gamma}\Gamma(q){\bf v}(q){\bf u}(q)^\top C_\infty(q,p){\bf v}(p)
\\
&=\,\biggl(\Gamma(p)\,-\,\frac 1{2\pi\i }\int_{q\in\gamma}\bigl(\Gamma(q_+)-\Gamma(q_-)\bigr) C_\infty(q,p)\biggr){\bf v}(p)
\\
&=\,\biggl(\Gamma(p)\,-\,\res{q=\infty}\Gamma(q) C_\infty(q,p)\,-\,\res{q=p}\Gamma(q) C_\infty(q,p)\,-\,\sum_{j}\res{q=t_j}\Gamma(q) C_\infty(q,p)\biggr){\bf v}(p)
\\
&=\,{\bf v}(p)\,.
\end{aligned}
\ee
Here, we have used the following identities
\be
\begin{aligned}
\res{q=\infty}\Gamma(q) C_\infty(q,p)\,&=\,-\1 \,,
\\
\res{q=p}\Gamma(q) C_\infty(q,p)\,&=\,\Gamma(p)\,,
\\
\res{q=t_j}\Gamma(q) C_\infty(q,p)\,&=\,\res{q=t_j}\Bigl(\Gamma(q) G_j(q)\Bigr)\,\Bigl(G_j(q)^{-1}C_\infty(q,p)\Bigr)\,=\,0\,,
\end{aligned}
\ee
which follow from the fact that $\Gamma(\infty)=\1 $ and $\res{q=\infty}C_\infty(q,p)=-\1 $, that $\Gamma(q) G_j(q)$ and $G_j^{-1}(q)C_\infty(q,p)$ are analytic at $q=t_j$, and that $\res{q=p}C_\infty(q,p)=\1 $.
This proves the first statement.\\[2pt]

To prove the second statement, we first note that if $\Gamma$ is a solution to the RHP~\ref{RH:Gamma},  then $\Gamma+c {\bf m}^\top$ is also a solution for any $c\in\mathbb C^n$ (constant)  and $\forall {\bf m}\in\mathscr M$.
Thus, if the solution $\Gamma$ exists and is unique we have $\mathscr M=0$ and  $\ker(\Id-\mathbf K)=0$ (by Proposition~\ref{prop:ker}), and hence  $\Id-\mathbf K$ is invertible (by Proposition~\ref{prop:index}).

Conversely, if $\Id-\mathbf K$ is invertible, $\mathbf v\in\Ran(\Id-\mathbf K)\otimes\C^n$ and so a solution $\Gamma$ exists by the first part of the Theorem, which we already proved.
Moreover, if $\Gamma_1$ and $\Gamma_2$ are two solutions to RHP~\ref{RH:Gamma}, then each row $m^\top$ of $\Gamma_1-\Gamma_2$ solves RHP~\ref{RH:m} and so, by Proposition~\ref{prop:ker}, $\Gamma_1=\Gamma_2$.
\QED

\subsection{Associated (framed) vector bundle}
\label{assbundle}

Assume that a solution $\Gamma$ (not necessarily unique) of RHP~\ref{RH:Gamma} exists.
Then $\det\Gamma$ is a sectionally meromorphic scalar function on $\mathcal{R}$ and it is readily verified that it has no jump across $\gamma$ (because $\det J(p)\equiv 1$ in \eqref{jump}), hence it is actually a meromorphic function on $\mathcal{R}$.
In particular, $\div(\det \Gamma)=\wt T -T$ for a uniquely determined effective divisor $\wt T$ of degree $ng$\footnote{If $f$ is a meromorphic  section of a line bundle, we denote its divisor as $\div(f) = \sum_{p\in \mathcal R} {\mathrm {ord}}_p(f) [p]$. If ${\bf f}$ is a vector valued section, then $\div ({\bf f}) = \sum_{p\in \mathcal R} \min_j\{ {\mathrm {ord}}_p (f_j)\}[p]$.}
Denote $\wt T=\sum_{k}\wt n_k\wt t_k$.
Note that it may happen that $\mathrm{Supp}(T)\cap\mathrm{Supp}(\wt T)\not=\emptyset$, in which case some of the $t_j$ may coincide with some of the $\wt t_k$.
More precisely, we have $t_j\in\Supp(\wt T)$ if and only if $\det(\Gamma G_j)$ vanishes at $t_j$.

We now define the \textit{associated vector bundle} $\wt{\mathcal{E}}$ on $\mathcal{R}$ of degree $ng$ and rank $n$, framed at~$\infty$.
We make the simplifying assumption (which is generically valid) that $\mathrm{Supp}(\wt T)\cap \gamma=\emptyset$.
The necessary modifications to this construction when we lift this hypothesis are outlined in~Remark~\ref{rem:nongeneric}.

Consider the open cover formed by $\wt{\mathcal{U}}_0=\mathcal{R}\setminus\mathrm{Supp}(\wt T)$ and by a contractible open neighborhood $\wt{\mathcal{U}}_k$ of each $\wt t_k\in\mathrm{Supp}(\wt T)$, such that $\wt{\mathcal{U}}_k\cap \wt{\mathcal{U}}_{k'}=\emptyset$ for all $k\not=k'$ and that $\infty\not\in \wt{\mathcal{U}}_k$ for all $k$.
Then $\wt{\mathcal{E}}$ is defined by the following cocycle (relative to this open cover):
\be
\wt g_{k0}\,:\,\wt{\mathcal{U}}_k\cap\wt{\mathcal{U}}_0=\wt{\mathcal{U}}_k\setminus\lbrace \wt t_k\rbrace\,\longrightarrow \mathrm{GL}(n,\mathbb C)
\ee
where for all $p\in \wt{\mathcal{U}}_k\setminus\lbrace \wt t_k\rbrace$, 
\be
\wt g_{k0}(p)\,=\,\begin{cases}
\Gamma(p)&\mbox{if }\wt t_k\not\in\mathrm{Supp}(T),\\
\Gamma(p)G_j(p)&\mbox{if }\wt t_k=t_j\in\mathrm{Supp}(T).\\
\end{cases}
\ee 
Equivalently, the sheaf of sections of $\wt{\mathcal{E}}$ is identified with the sheaf of $\C^n$-valued meromorphic functions ${\bf f}$ on $\mathcal{R}$ with $\div ({\bf f})\geq - \wt T$ and such that ${\bf f}^\top \Gamma$ has a removable singularity at $\wt t_k\in\mathrm{Supp}(\wt T)\setminus\Supp(T)$ and ${\bf f}^\top \Gamma G_j$ has removable singularity at $\wt t_k=t_j\in\Supp(\wt T)\cap\Supp(T)$.
By construction, $\wt{\mathcal{E}}$ is framed at $\infty$ (by the constant vector-valued functions), and we have\footnote{We denote by $\mathrm{ord}_{p=t}\psi(p)$ the usual valuation of a meromorphic function $\psi$ at $t$.}
\be
\mathrm{ord}_{p=\wt t_k}\det\Gamma(p)\,=\,\wt n_k-\sum_j\delta_{t_j=\wt t_k}n_j
\ee
hence
\be
\mathrm{ord}_{p=\wt t_k}\det \wt g_{k0}(p)\,=\,\mathrm{ord}_{p=\wt t_k}\det \Gamma(p)\,+\sum_{j}\delta_{t_j=\wt t_k}\mathrm{ord}_{p=t_j}\det G_j(p)\,=\,\wt n_k\,,
\ee
as $\mathrm{ord}_{p=t_j}\det G_j=n_j$.
This proves that the determinant line bundle ${\bigwedge}^n\wt{\mathcal{E}}$ is the line bundle corresponding to the divisor $\wt T$, hence the degree of $\wt{\mathcal{E}}$ is indeed $ng$.
We call $\wt{\mathcal{E}}$ the associated (framed) vector bundle.

Let $H^0\bigl(\wt{\mathcal{E}}(-\infty)\bigr)$ be the vector space of holomorphic sections of $\wt{\mathcal{E}}$ vanishing at $\infty$. Following  the previous discussion, we identify $H^0\bigl(\wt{\mathcal{E}}(-\infty)\bigr)$ with the vector space of $\C^n$-valued meromorphic functions ${\bf f}$ on $\mathcal{R}$ vanishing at $\infty$ and such that $\div ({\bf f})\geq -\wt T$ and that ${\bf f}^\top \Gamma$ has a removable singularity at $\wt t_k\in\mathrm{Supp}(\wt T)\setminus\Supp(T)$ and $f^\top \Gamma G_j$ has removable singularity at $\wt t_k=t_j\in\Supp(\wt T)\cap\Supp(T)$.

We observe that since $\wt{\mathcal{E}}$ is framed at $\infty$, by the Riemann--Roch theorem we have
\be
\label{eq:h1F}
h^1(\wt{\mathcal{E}})\,=\,h^0(\wt{\mathcal{E}})-n\,=\,\dim H^0\bigl(\wt{\mathcal{E}}(-\infty)\bigr)\,.
\ee

\begin{proposition}\label{prop:h1F} 
The correspondence ${\bf f}\mapsto {\bf m}=\Gamma^\top {\bf f}$ establishes a linear isomorphism $H^0\bigl(\wt{\mathcal{E}}(-\infty)\bigr)\to\mathscr M$. 
In particular,
\be 
\dim\mathscr M\,=\,\dim\ker (\Id-\mathbf K)\,=\,\dim \coker(\Id-\mathbf K)\,=\,h^1(\wt{\mathcal{E}})\,.
\ee
\end{proposition}
\noindent{\bf Proof.} 
First, assume ${\bf f}\in H^0\bigl(\wt{\mathcal{E}}(-\infty)\bigr)$. As explained above, this means that ${\bf f}=(f_1,\dots,f_n)^\top$ is a vector-valued meromorphic function on $\mathcal{R}$ with $\div ({\bf f})\geq -\wt T+\infty$ and 
\be
{\bf f}^\top(p) \Gamma(p)\text{ analytic at }p=\wt t_k\quad\text{for all }\wt t_k\in\mathrm{Supp}(\wt T)\setminus\mathrm{Supp}(T)
\ee
and
\be
{\bf f}^\top(p) \Gamma(p)G_j(p)\text{ analytic at }p=\wt t_k\quad\text{for all }\wt t_k=t_j\in\mathrm{Supp}(\wt T)\cap\mathrm{Supp}(T).
\ee
Then, since $\Gamma$ satisfies the matrix non-homogeneous RHP~\ref{RH:Gamma} it is immediate to verify that ${\bf m}=\Gamma^\top {\bf f}$ satisfies vector homogeneous RHP~\ref{RH:m}, i.e., that ${\bf m}\in\mathscr M$.
Conversely, if ${\bf m}\in\mathscr M$ it is immediate to verify that ${\bf f}=\Gamma^{-\top}{\bf m}\in H^0\bigl(\wt{\mathcal{E}}(-\infty)\bigr)$.

The final chain of equalities follows from Propositions~\ref{prop:index} and~\ref{prop:ker} and from equation~\eqref{eq:h1F}.
\QED

\begin{remark}\label{rem:nongeneric}
Suppose $\Supp(\wt T)\cap\gamma\not=\emptyset$, say, suppose $\wt t_k\in\gamma$.
To define the transition function near $\wt t_k$ it suffices to construct a germ of analytic matrix-valued function at $\wt t_k$.
Let $z = \zeta(p)$ be a local holomorphic coordinate defined for $p$ in an open neighborhood $\mathcal U$ of $\wt t_k$.
Without loss of generality we can assume $\zeta(\wt t_k)=0$ and $\zeta(\mathcal U) = \{|z|<1\}$.
Let $\wt \gamma = \zeta(\gamma\cap\mathcal U)$, an arc passing through $z=0$.
Pushing forward the local RHP to the $z$-plane we obtain a standard RHP on the $z$-plane whose jump is of the form $\wt J (z)= \1 + N(z)$, $z\in \wt \gamma$ and $N(z)$ a smooth nilpotent matrix ($N(z)^2\equiv 0$) of rank at most $1$.
Let $\rho(|z|)$ be a smooth bump function identically equal to $1 $ for $|z|<\epsilon$ and identically zero for $|z|>2\epsilon$ and $\epsilon <\frac 1 2$. Consider now the RHP $H_+(z) = H_-(z) (\1 + \rho(|z|) N(z))$, $H(\infty)=\1$.  This is also an RHP of the IIKS type, corresponding to an integrable operator (without singularity on the diagonal)  supported in a small neighbourhood of $z=0$. Since the Hilbert--Schmidt norm of such an operator tends to zero as $\epsilon\to 0$ we guarantee that its ${\det}_2$ is non-zero for $\epsilon$ small enough and hence the operator is invertible, thus guaranteeing the existence of the solution to the RHP for $H$ (note that $\det H\equiv 1$). So now $H(\zeta(p))$ solves the exact jump condition in a (smaller) neighbourhood of  $\wt t_k$. Now the matrix $\wt G_k(p) = \Gamma(p) H(\zeta(p))^{-1}$ extends to a locally analytic matrix--valued function at $\wt t_k$ and  can be used as transition functions of the associated bundle near $\wt t_k$.
\end{remark}

\begin{remark}
Alternatively, the associated bundle $\wt{\mathcal E}$ can be defined by postulating that its sheaf of holomorphic sections consists of $\C^n$-valued (as column vectors) functions $\mathbf m$ meromorphic away from $\gamma$, with poles only at $t_j\in\mathrm{Supp}(T)$ such that ${\bf m}^\top G_j$ has a removable singularity at $t_j$, with continuous boundary values ${\bf m}_\pm$ at any point of the relative interior of $\gamma$ satisfying ${\bf m}_+^\top-{\bf m}_-^\top=2\pi\i  {\bf m}_-^\top {\bf v}{\bf u}^\top$, and with at most logarithmic singularities near any endpoint of components of $\gamma$.
One can show that these conditions define a locally free sheaf of rank $n$ and that the degree of the associated vector bundle is exactly $ng$.
In fact, equivalence with the previous description of $\wt{\mathcal E}$ is realized by the map ${\bf f}\mapsto {\bf m}=\Gamma^\top {\bf f}$, whenever a RHP solution~$\Gamma$ exists.

It is worth observing that this description of $\wt{\mathcal E}$ is more intrinsic as it does not depend on the choice (actually, not even on the existence) of a RHP solution~$\Gamma$. On the other hand it does not realize $\wt{\mathcal E}$ as a framed vector bundle, the framing being defined exactly by a RHP solution~$\Gamma$, if any exists.
\end{remark}

\subsection{Resolvent}

Let us now assume that the solution $\Gamma$ to RHP~\ref{RH:Gamma} exists and is unique.
Let $\wt{\mathcal{E}}$ be the associated bundle and let $\wt C_\infty(q,p)$ be the matrix Cauchy kernel associated to $\wt{\mathcal{E}}$.
Note that the necessary condition $h^1(\wt{\mathcal{E}})=0$ to define the matrix Cauchy kernel is guaranteed by Proposition~\ref{prop:h1F}.

\begin{shaded}
\begin{theorem}\label{thm:2}
Assume that the solution $\Gamma$ of the  Riemann--Hilbert problem~\ref{RH:Gamma} exists and is unique.
Let $\wt{\mathcal{E}}$ be the associated (framed) vector bundle described in Section \ref{assbundle},   and $\wt C_\infty(q,p)$ be the matrix Cauchy kernel constructed from the Tyurin data associated  with $\wt{\mathcal{E}}$. Then, the resolvent $\mathbf R=(\Id-\mathbf K)^{-1}-\Id$, whose  existence is guaranteed  by~Theorem~\ref{thm:1},  is given by
\be
\label{eq:resolvent}
\mathbf R[\phi](p)\,=\,\int_{q\in\gamma} \phi(q)\,{\bf U}(q)^\top\,\wt C_\infty(q,p)\, {\bf V}(p)
\ee
where
\be\label{eq:UVoperator}
{\bf U}\,=\,\Gamma^{-\top}\,{\bf u}
\,,\qquad
{\bf V}\,=\,\Gamma\,{\bf v}\,=\,(\Id-\mathbf K)^{-1}[{\bf v}]\,.
\ee
\end{theorem}
\end{shaded}
\noindent{\bf Proof.} 
We start by observing that  the necessary condition $h^1(\wt{\mathcal{E}})=0$ to define the matrix Cauchy kernel is guaranteed by Proposition~\ref{prop:h1F}.
To complete the proof 
it is enough to verify that, if we define~$\mathbf R$ by~\eqref{eq:resolvent}, we have the identity $\mathbf R\,\mathbf K\,=\,\mathbf R\,-\,\mathbf K$. This is equivalent to showing that
\be
\label{eq:tobeshown}
\int_{r\in \gamma} {\bf U}(q)^\top \wt C_\infty(q,r) {\bf V}(r) {\bf u}(r)^\top C_\infty(r,p) {\bf v}(p)\,=\,{\bf U}(q)^\top\wt C_\infty(q,p) {\bf V}(p)-{\bf u}(q)^\top C_\infty(q,p) {\bf v}(p)\,.
\ee
To verify  this identity, we compute, using ${\bf V}=\Gamma {\bf v}$ and Cauchy's residue  theorem,
\be
\label{eq:shown}
\begin{aligned}
\int_{r\in \gamma}  \wt C_\infty(q,r) {\bf V}(r) {\bf u}(r)^\top C_\infty(r,p) \,
&=\,\int_{r\in \gamma}\wt C_\infty(q,r) \Gamma(r) {\bf v}(r) {\bf u}(r)^\top C_\infty(r,p) 
\\
&=\,\frac 1{2\pi\i }\int_{r\in\gamma}\wt C_\infty(q,r) \Bigl(\Gamma(r_+)-\Gamma(r_-)\Bigr) C_\infty(r,p) 
\\
&=\,\res{r=p}\bigl(\wt C_\infty(q,r) \,\Gamma(r)\, C_\infty(r,p)\bigr)\,+\,\res{r=q}\bigl(\wt C_\infty(q,r) \,\Gamma(r)\, C_\infty(r,p)\bigr)
\\
&=\,\wt C_\infty(q,p) \,\Gamma(p)\,-\,\Gamma(q)\, C_\infty(q,p)
\end{aligned}
\ee
where we note that the only poles of $\wt C_\infty(q,r) \,\Gamma(r)\, C_\infty(r,p)$ with respect to the variable $r$  are at $r=q,p$. Indeed, the other singularities at $r=\infty$, $r=t_j\in\mathrm{Supp}(T)$, and $r=\wt t_k\in \mathrm{Supp}(\wt T)$ are removable:
\begin{itemize}
\item at $r=\infty$ because $C_\infty(r,p)$ has a simple pole but $\wt C_\infty(q,r)$ has a zero;
\item at $r=t_j\not\in\mathrm{Supp}(\wt T)$ because $\Gamma(r) C_\infty(r,p)=\bigl(\Gamma(r)G_j(r)\bigr)\bigl(G_j(r)^{-1}C_\infty(r,p)\bigr)$ which is product of functions analytic at $r=t_j$;
\item at $r=\wt t_k\not\in\mathrm{Supp}(T)$ because $\wt C_\infty(q,r)\,\Gamma(r)$ is analytic by construction of the associated bundle $\wt{\mathcal{E}}$ and general properties of the matrix Cauchy kernel;
\item at $r=t_j=\wt t_k\in\mathrm{Supp}(T)\cap\mathrm{Supp}(\wt T)$ because 
\be
\wt C_\infty(q,r)\,\Gamma(r)\,C_\infty(r,p)\,=\,\bigl(\wt C_\infty(q,r)\,\Gamma(r)\,G_j(r)\bigr)\,\bigl(G_j(r)^{-1}\,C_\infty(r,p)\bigr)
\ee
and $\wt C_\infty(q,r)\,\Gamma(r)\,G_j(r)$ is analytic at $r=t_j$ by construction of the associated bundle $\wt{\mathcal{E}}$ and general properties of the matrix Cauchy kernel and $G_j(r)^{-1}\,C_\infty(r,p)$ is analytic at $r=t_j$ by general properties of the matrix Cauchy kernel.
\end{itemize}
Multiplying~\eqref{eq:shown} on the left by ${\bf U}(q)^\top={\bf u}(q)^\top\Gamma(q)^{-1}$, and on the right  by ${\bf v}(p)$ we obtain the desired identity~\eqref{eq:tobeshown}, in view of the relations ${\bf U}=\Gamma^{-\top} {\bf u}$ and ${\bf V}=\Gamma {\bf v}$.
\QED

Let us finally show how to express the inverse of the solution $\Gamma$ of the  Riemann--Hilbert problem~\ref{RH:Gamma}, provided the solution $\Gamma$ is unique.

\begin{proposition}
With the notation of the previous sections, if the solution $\Gamma$ to Riemann--Hilbert problem~\ref{RH:Gamma} exists and is unique, in which case $h^1(\wt{\mathcal{E}})=0$, we have
\be
\label{eq:GammaInverse}
\Gamma^{-1}(p)\,=\,\1 \,-\,\int_{q\in\gamma}{\bf v}(q)\,{\bf U}(q)^\top\,\wt C_\infty(q,p)\,,
\ee
where, as above, ${\bf U}=\Gamma_\pm^{-\top}{\bf u}$, independent of the choice of boundary value.
\end{proposition}
\noindent{\bf Proof.} 
Let $\wt\Gamma=\wt\Gamma(p)$ be the right-hand side of~\eqref{eq:GammaInverse}, such that we need to show $\wt\Gamma=\Gamma^{-1}$.
The same arguments used above show that:
\begin{itemize}
\item $\wt\Gamma$ is meromorphic in $\mathcal{R}\setminus\gamma$;
\item $\wt\Gamma$ has poles only at $\wt t_k\in\mathrm{Supp}(\wt T)$ and $\wt \Gamma \Gamma$ has a removable singularity at $\wt t_k\in\mathrm{Supp}(\wt T)\setminus\mathrm{Supp}(T)$ and $\wt \Gamma \Gamma G_j$ has a removable singularity at $\wt t_k=t_j\in\mathrm{Supp}(\wt T)\cap\mathrm{Supp}(T)$;
\item $\wt\Gamma$ has continuous boundary values $\wt\Gamma_\pm$ along the relative interior of $\gamma$ satisfying 
\be
\wt\Gamma_+-\wt\Gamma_-=-2\pi\i {\bf v} {\bf U}^\top =-2\pi\i  {\bf v}{\bf u}^\top\Gamma^{-1};\ee
\item $\wt\Gamma(\infty)=\1 $.
\end{itemize}
Let us define $\Xi=\Gamma^{-1}-\wt\Gamma$. The above properties (and the properties of $\Gamma$) imply that
\begin{itemize}
\item $\Xi$ extends analytically across $\gamma$ and therefore it is meromorphic in $\mathcal{R}$;
\item $\Xi$ has poles only at $\wt t_k\in\mathrm{Supp}(\wt T)$ and $\Xi \Gamma$ has a removable singularity at $\wt t_k\in\mathrm{Supp}(\wt T)\setminus\mathrm{Supp}(T)$ and $\Xi \Gamma G_j$ has a removable singularity at $\wt t_k=t_j\in\mathrm{Supp}(\wt T)\cap\mathrm{Supp}(T)$;
\item $\Xi(\infty)=0$.
\end{itemize}
Note that we used the fact that $\Gamma^{-1}$ is analytic at $t_j\in\mathrm{Supp}(T)\setminus\mathrm{Supp}(\wt T)$, by construction.

It follows that each column of $\Xi^\top$ is in $H^0\bigl(\wt{\mathcal{E}}(-\infty)\bigr)$.
Since $h^1(\wt{\mathcal{E}})=0$, we have $\Xi=0$ identically.
\QED

A remark here is in order: one {\it needs} the Tyurin data of both vector bundles $\mathcal E, \wt{ \mathcal E}$ in order to compute the resolvent. This information is, however, encoded in the solution to the same RHP \ref{RH:Gamma}.

\section{Logarithmic differential of the Fredholm determinant and Fay--Malgrange form}

In view of potential applications we want to express the variational formula for the Fredholm determinants of the operator $\mathbf K$. 
A word of warning here is in order. Even if the operator $\mathbf K$ is Hilbert--Schmidt only, and not necessarily of trace class, for the discussion of these variational formul\ae, this is irrelevant as we can define the Fredholm determinant by its series of integrals, or, which is the same by 
\be
\tau\,=\,{\det}_2\le(\Id - \mathbf K\ri) {\rm e}^{-\int_{\gamma} K(p,p)}. 
\ee
Here ${\det}_2$ denotes the \textit{Carleman regularized determinant}, which is defined for Hilbert--Schmidt operators (and continuous in their natural norm). 

Let $\mathbf K$ be an integrable operator (in genus $g$) depending on $x=(x_1,\dots,x_N)\in\mathcal X$ for some open domain $\mathcal X\subseteq\R^N$.
More precisely, we now allow the vector-valued functions ${\bf u},{\bf v}$ on $\gamma$ as well as the Tyurin coordinates of the framed vector bundle $\mathcal{E}$ (which enter the matrix Cauchy kernel appearing in $\mathbf K$) to have dependence of class $C^1$ on $x\in \mathcal X$.

Moreover, we assume that the Fredholm determinant $\tau$ exists and is nonzero for all $x\in\mathcal X$ and is of class $C^1$ on $\mathcal X$.

Let us denote by $\delta$ the total differential with respect to the variables~$x$.
Under these analytical assumptions, we can apply Jacobi's variational identity, which yields
\be
\delta\ln\tau \,=\,-\tr\bigl(\big( (\Id-\mathbf K)^{-1} - \Id\big)\,\delta \mathbf K\bigr) - \int_{\gamma} \delta K(p,p)
\,=\,-\int_\gamma \delta K(p,p)\,-\,\tr\bigl(\mathbf R\,\delta \mathbf K\bigr)\,.
\ee
The goal of this section is the proof of the following theorem. 
\begin{shaded}
\begin{theorem}\label{thm:FayMalgrange}
We have
\be
\label{dlntau}
\begin{aligned}
\delta\ln\tau\,&=\,\frac1{2\pi\i}\int_\gamma\tr\Bigl(\bigl(\Gamma^{-1}_-\,\d \Gamma_- \,-\, \Gamma^{-1}_-\wt A \Gamma_-\bigr)\,\delta J\,J^{-1}\Bigr)\\
&\qquad +\,\sum_{j}\res{t_j}\tr\Bigl(\bigl(\Gamma^{-1}\,\d \Gamma \,-\, \Gamma^{-1}\wt A \Gamma\,+\,A\bigr)\,\delta G_j\,G_j^{-1}\Bigr)\\
&\qquad +\,\int_{\gamma}\delta\bigl({\bf u}^\top\,\d {\bf v}\bigr)\,+\,\frac 1{4\pi\i }\int_\gamma\tr\Bigl(\d J\,J^{-1}\,\delta J\,J^{-1}\Bigr)\,.
\end{aligned}
\ee
\end{theorem}
\end{shaded}

\begin{remark}
\label{remnomoduli}
The residue term on the second line of \eqref{dlntau} requires the computation of the variations of the local transition functions $G_j$. The term vanishes if the deformation is trivial as a deformation of the bundle, namely, if $G_j^{-1} \delta G_j = H_j$ for some locally holomorphic matrix function $H$ (note the order of the factors). To see this assume, for simplicity at first,  that $\Supp(\wt T) \cap \Supp(  T) =\emptyset$ so that, after using the cyclicity of the trace, the only terms with a pole at $t_j$ are $\Gamma^{-1} \d \Gamma +A$. Using the cyclicity of the trace we have, in the residue, the expression
\be
\tr\big(G_j^{-1} (\Gamma^{-1} \d \Gamma + A)G_j H_j \big)
\ee
which is locally analytic. This follows from the fact that $F_j:= \Gamma G_j$ is locally analytic and analytically invertible near $t_j$, so that the above rewrites as 
\be
\tr\big(\le(F_j^{-1}\d F_j   - G_j^{-1}\d G_j  + G_j^{-1}A G_j\ri) H_j \big).
\ee
It was shown in~\cite[Theorem~6.3]{BertolaNortonRuzza} that the expression  $- G_j^{-1}\d G_j  + G_j^{-1}A G_j$ is locally analytic at the Tyurin point (in loc. cit. our $G_j$ here is denoted $P$). 
The argument is analogous if $t_j$ belongs also to $\wt T$. In this case, if $\wt G_j$ denotes  the transition function for $\wt {\mathcal E}$ at $t_j$, then $\wt G_j^{-1} \Gamma G_j = F_j$ is now locally analytic and locally analytically invertible.
Then the term in the residue can be rewritten by setting $\Gamma = \wt G_j F_j G_j^{-1} $ as 
\bea
\tr\Bigl(\bigl(  G_j F_j^{-1} \wt G_j^{-1} \d \wt G_j  F_j G_j^{-1}  + G_j F_j^{-1}\d  F_j G_j^{-1} - \d   G_j G_j^{-1} \,-\, \Gamma^{-1}\wt A \Gamma\,+\,A\bigr)\, G_j H_j G_j^{-1}\Bigr) = \cr
=\tr\Bigl(  F_j^{-1} \underbrace{\le( \wt G_j^{-1} \d \wt G_j - \wt G_j^{-1} \wt A \wt G_j\ri)}_{\mathcal O(1)}  F_j H_j  +  F_j^{-1}\d  F_j H_j
+ \underbrace{\le( - G_j^{-1}\d   G_j+ G_j^{-1}A G_j \ri)}_{\mathcal O(1)} H_j \Bigr), 
\eea
so that all terms are analytic at $t_j$ and the residue vanishes.
\end{remark}

Introducing the kernels
\be
K(q,p)\,=\,{\bf u}(q)^\top C_\infty(q,p)\,{\bf v}(p)\,,\qquad
R(q,p)\,=\,{\bf u}(q)^\top\Gamma(q)^{-1}\wt C_\infty(q,p)\Gamma(p){\bf v}(p)\,,
\ee
this becomes
\be
\label{eq:dlogintermediate}
\delta\ln\tau\,=\,-\int_{q\in\gamma}\delta K(q,q)\,-\,\iint_{p,q\in\gamma}R(q,p)\,\delta K(p,q)\,.
\ee
Let us compute the two terms in the right-hand side.
For the first one, we have 
\be 
K(q,q)\,=\,\lim_{p\to q}K(q,p)\,=\,{\bf u}(q)^\top A(q){\bf v}(q)-{\bf u}(q)^\top\d {\bf v}(q)
\ee
where we have used~\eqref{eq:defA} and set
\be
{\bf u}(q)^\top \,A(q)\,{\bf v}(q)\,:=\,{\bf u}(q)^\top\, A_\zeta(\zeta(q))\,{\bf v} (q)\,\d\zeta(q),
\ee
which is a well-defined differential along $\gamma$,  defined independently of the choice of local holomorphic coordinate $\zeta$ thanks to~\eqref{eq:Atransf} and to the assumption \eqref{nonsing}.
Thus,
\be
-\int_{q\in\gamma}\delta K(q,q)\\=\int_{\gamma} \delta ({\bf u}^\top\d {\bf v} \,-\,{\bf u}^\top A\,{\bf v})\,.
\ee
For the other term in \eqref{eq:dlogintermediate} we compute, using the cyclic property of the trace,
\be
\begin{aligned}
&\int_{q\in\gamma}\int_{p\in\gamma}R(q,p)\,\delta K(p,q)\\
&\quad
=\,
\int_{q\in\gamma}\int_{p\in\gamma}{\bf u}(q)^\top\Gamma(q)^{-1}\,\wt C_\infty(q,p)\,\Gamma(p)\,{\bf v}(p)\biggl(\delta {\bf u}(p)^\top \,C_\infty(p,q)\,{\bf v}(q)\\
&\qquad\qquad\qquad\qquad\qquad\qquad\qquad
+\,{\bf u}(p)^\top \,\delta C_\infty(p,q)\,{\bf v}(q)\,+\,{\bf u}(p)^\top \,C_\infty(p,q)\,\delta {\bf v}(q)\biggr)\\
&\quad=\,\int_{q\in\gamma}\PV\int_{p\in\gamma}\tr\Bigl({\bf v}(q)\,{\bf u}(q)^\top\,\Gamma(q)^{-1}\,\wt C_\infty(q,p)\,\Gamma(p)\,{\bf v}(p)\,\delta {\bf u}(p)^\top \,C_\infty(p,q)\Bigr)
\\&\ \quad\quad+\,\int_{q\in\gamma}\int_{p\in\gamma}\tr\Bigl(\Gamma(q)^{-1}\,\wt C_\infty(q,p)\,\Gamma(p)\,{\bf v}(p)\,{\bf u}(p)^\top \,\delta C_\infty(p,q)\,{\bf v}(q)\,{\bf u}(q)^\top\Bigr)
\\&\ \quad\quad+\,\int_{q\in\gamma}\PV\int_{p\in\gamma}\tr\Bigl(\Gamma(q)^{-1}\,\wt C_\infty(q,p)\,\Gamma(p)\,{\bf v}(p) \,{\bf u}(p)^\top \,C_\infty(p,q)\,\delta {\bf v}(q)\,{\bf u}(q)^\top\Bigr)\,.
\end{aligned}
\ee

We observe that the original integrand $R(q,p)\,\delta K(p,q)$ is regular at $p=q$.
On the other hand, the integrands in first and third lines of the last expression in the above chain of equalities are not regular at $p=q$, and therefore have to be regularized (in the same way for both terms), and we do it by taking the inner integrals in the Cauchy principal value sense (see Remark~\ref{rem:PV}).

In each of the three double integrals above, only at most one of the two integrals is singular (taken in the sense of the principal value) while the other is ordinary.
Following  Gakhov (see \cite[Chapter~I, \S~7.1]{Gakhov}), we can exchange the order of integration in the first line; renaming variables $p\leftrightarrow q$ we get
\be
\label{RdK}
\int_{q\in\gamma}\int_{p\in\gamma}R(q,p)\,\delta K(p,q)=\int_{q\in\gamma}(\mathscr I_1+\mathscr I_2+\mathscr I_3)
\ee
where
\be
\label{threeI}
\begin{aligned}
\mathscr I_1(q)\,&=\,\PV\int_{p\in\gamma}\tr\Bigl({\bf v}(p)\,{\bf u}(p)^\top\,\Gamma(p)^{-1}\,\wt C_\infty(p,q)\,\Gamma(q)\,{\bf v}(q)\,\delta {\bf u}(q)^\top \,C_\infty(q,p)\Bigr)\,,\\
\mathscr I_2(q)\,&=\,\int_{p\in\gamma}\tr\Bigl(\Gamma(q)^{-1}\,\wt C_\infty(q,p)\,\Gamma(p)\,{\bf v}(p)\,{\bf u}(p)^\top \,\delta C_\infty(p,q)\,{\bf v}(q)\,{\bf u}(q)^\top\Bigr)\,,\\
\mathscr I_3(q)\,&=\,\PV\int_{p\in\gamma}\tr\Bigl(\Gamma(q)^{-1}\,\wt C_\infty(q,p)\,\Gamma(p)\,{\bf v}(p) \,{\bf u}(p)^\top \,C_\infty(p,q)\,\delta {\bf v}(q)\,{\bf u}(q)^\top\Bigr)\,.
\end{aligned}
\ee

\begin{remark}\label{rem:PV}
Observe that although the arguments inside the trace in $\mathscr I_1,\mathscr I_3$ diverge as $\bigl(\zeta(p)-\zeta(q)\bigr)^{-2}$ as $p\to q$, due to the assumption \eqref{nonsing} and the cyclic property of the trace, the apparent double poles in the integrands in $\mathscr I_1$ and $\mathscr I_3$  cancel, leaving at most simple poles  $\bigl(\zeta(p)-\zeta(q)\bigr)^{-1}$ as $p\to q$ and so the Cauchy principal value is well-defined.
\end{remark}

Let us denote by  $\Delta[f]=f_+-f_-$  the difference of boundary values at $\gamma$ of a sectionally meromorphic function $f$ on $\mathcal R$ with continuous boundary values and jump discontinuity along $\gamma$. Using now  the cyclic property of the trace and the jump conditions $\Delta[\Gamma]=2\pi\i  \Gamma {\bf v} {\bf u}^\top$ and $\Delta[\Gamma^{-1}]=-2\pi\i  {\bf v} {\bf u}^\top \Gamma^{-1}$ we can rewrite \eqref{threeI} as follows
\be
\begin{aligned}
\mathscr I_1(q)\,&=\,-\frac 1{2\pi\i }\,\PV\int_{p\in\gamma}\tr\Bigl(\Delta[\Gamma(p)^{-1}]\,\wt C_\infty(p,q)\,\Gamma(q)\,{\bf v}(q)\,\delta {\bf u}(q)^\top\, C_\infty(q,p)\Bigr)\,,
\\
\mathscr I_2(q)\,&=\,\frac 1{2\pi\i }\int_{p\in\gamma}\tr\Bigl(\Gamma(q)^{-1}\,\wt C_\infty(q,p)\,\Delta[\Gamma(p)] \,\delta C_\infty(p,q)\,{\bf v}(q)\,{\bf u}(q)^\top\Bigr)\,,
\\
\mathscr I_3(q)\,&=\,\frac 1{2\pi\i }\,\PV\int_{p\in\gamma}\tr\Bigl(\Gamma(q)^{-1}\,\wt C_\infty(q,p)\,\Delta[\Gamma(p)] \,C_\infty(p,q)\,\delta {\bf v}(q)\,{\bf u}(q)^\top\Bigr)\,.
\end{aligned}
\ee

In the interest of clarity we state the following application of Cauchy theorem which will be useful in the evaluation of these integrals.

\begin{lemma}
\label{lemma:Cauchy}
Suppose $\Psi(p)$ is a sectionally meromorphic differential on $\mathcal R$, with jump discontinuity at $\gamma$ and also a singularity at $p=q\in\gamma$ of the following form: in a local holomorphic coordinate $\zeta$ defined in a neighborhood of $q$ we have
\be
\Psi(p)\,=\,\left(\frac{b}{\bigl(\zeta(p)-\zeta(q)\bigr)^2}+\frac{c_\pm(q)}{\zeta(p)-\zeta(q)}+O(1)\right)\d\zeta
\ee
as $p$ tends to $q$ from the left ($+$) or right ($-$), where we emphasize that $b$ does not depend on the side of $\gamma$  from which $p$ approaches $q$.
Then
\be
\frac 1{2\pi\i}\,\PV\int_{p\in\gamma}\Delta[\Psi(p)]\,=\,  \sum_{z\in\mathcal R\setminus\gamma} \res{p=z}\Psi(p)\,+\,\, \frac{ c_+(q)+c_-(q)}2\,.
\ee
\end{lemma}


\subsubsection*{Evaluation of $\mathscr I_1$}

We define
\be
\label{psi1}
\Psi_1(p):=\tr\bigl(\Gamma(p)^{-1}\,\wt C_\infty(p,q)\,\Gamma(q)\,{\bf v}(q)\,\delta {\bf u}(q)^\top\, C_\infty(q,p)\bigr),
\ee
assuming $q\in\gamma$, and apply Lemma~\ref{lemma:Cauchy}.
The only possible poles of $\Psi_1(p)$ for $p\in\mathcal R\setminus\gamma$ are $p=\infty$, $p=t_j\in\Supp(T)$, and $p=\wt t_k\in\Supp(\wt T)$.
We claim that none is actually a pole of $\Psi_1(p)$.

\begin{itemize}
\item At $p=\infty$, $\wt C_\infty(p,q)$ has a pole and $C_\infty(q,p)$ has a zero. 
\item Near $p=t_j\in\Supp(T)\setminus\Supp(\wt T)$, we use the cyclicity of the trace to write
\be
\Psi_1(p)=\tr\Bigl(\wt C_\infty(p,q)\,\Gamma(q)\,{\bf v}(q)\,\delta {\bf u}(q)^\top\, C_\infty(q,p)\,G_j(p)\,\bigl(\Gamma(p)\,G_j(p)\bigr)^{-1}\Bigr)
\ee
which is regular at $p=t_j$ because $C_\infty(q,p)\,G_j(p)$ and $\bigl(\Gamma(p)\,G_j(p)\bigr)^{-1}$ are regular at $p=t_j$.
\item Near $p=\wt t_k\in\Supp(\wt T)\setminus\Supp(T)$, we have
\be
\Psi_1(p)=\tr\Bigl(\Gamma(p)^{-1}\,\wt C_\infty(p,q)\,\Gamma(q)\,{\bf v}(q)\,\delta {\bf u}(q)^\top\, C_\infty(q,p)\Bigr)
\ee
which is regular at $p=\wt t_k$ because $\Gamma(p)^{-1}\,\wt C_\infty(p,q)$ is regular at $p=\wt t_k$.
\item The case $\mathrm{Supp}(T)\cap\mathrm{Supp}(\wt T)\not=\emptyset$ is treated in a similar way by using the cyclic property of the trace and writing
\be
C_\infty(q,p)\,\Gamma(p)^{-1}\,\wt C_\infty(p,q)\,=\,
\bigl(C_\infty(q,p)\,G_j(p)\bigr)\,\bigl(\Gamma(p)\,G_j(p)\bigr)^{-1}\, \wt C_\infty(p,q)
\ee
which is regular at $p=t_j=\wt t_k\in\mathrm{Supp}(T)\cap\mathrm{Supp}(\wt T)$.
\end{itemize}

As $p\to q$ from the left ($+$) or right ($-$) we have, in a local holomorphic coordinate $\zeta:\mathcal U\to\C$ with $p,q\in \mathcal U$ and using~\eqref{eq:defA},
\bea
C_\infty(q,p)\,\Gamma(p)^{-1}\,\wt C_\infty(p,q)\,=&\,\biggl(A_\zeta(\zeta(q))\d \zeta(q)\Gamma_\pm(q)^{-1}-\Gamma_\pm(q)^{-1}\wt A_\zeta(\zeta(q))\d\zeta(q)-\d\bigl(\Gamma^{-1}_{\pm}(q)\bigr)\biggr)\frac{\d\zeta(p)}{\zeta(p)-\zeta(q)}\cr
&-\frac{\Gamma_\pm(q)^{-1}\,\d\zeta(q)\,\d\zeta(p)}{\bigl(\zeta(p)-\zeta(q)\bigr)^2}\,+\,O(1).
\label{417}
\eea
When inserting \eqref{417} into the expression for $\Psi_1$ \eqref{psi1} we see that the most singular term in the expansion at $p=q$ is independent of the boundary value:
\bea
\Psi_1(p) =&-\frac { \tr \le(\Gamma^{-1}_\pm (q) \Gamma(q) {\bf v}(q) \delta{\bf u}^\top\!\!(q) \ri)}
{(\zeta(p)-\zeta(q))^2} \d \zeta(p) \d\zeta(q) (1 + \mathcal O(\zeta(p)-\zeta(q)))
=\cr
=&- \frac { \tr \le( {\bf v}(q) \delta{\bf u}^\top\!\!(q) \ri)}
{(\zeta(p)-\zeta(q))^2} \d \zeta(q) \d \zeta(p) (1 + \mathcal O(\zeta(p)-\zeta(q))),
\eea
where we have used that $\Gamma(q){\bf v}(q) = \Gamma_+(q){\bf v}(q) = \Gamma_-(q){\bf v}(q)$ does not depend on the boundary value.
Hence we can apply  Lemma~\ref{lemma:Cauchy} and obtain
\be
\label{I1final}
\begin{aligned}
\mathscr I_1&=-\frac 12\tr\biggl[\Bigl(
A_\zeta(\zeta(q))\d \zeta(q)\,-\,\Gamma_+(q)^{-1}\wt A_\zeta(\zeta(q))\d\zeta(q)\,\Gamma_+(q)\,-\,\d\bigl(\Gamma^{-1}_{+}(q)\bigr)\,\Gamma_+(q)\Bigr)\,{\bf v}(q)\,\delta {\bf u}(q)^\top\biggr]
\\
&\quad-\frac 12\tr\biggl[\Bigl(
A_\zeta(\zeta(q))\d \zeta(q)\,-\,\Gamma_-(q)^{-1}\wt A_\zeta(\zeta(q))\d\zeta(q)\,\Gamma_-(q)\,-\,\d\bigl(\Gamma^{-1}_{-}(q)\bigr)\,\Gamma_-(q)\Bigr)\,{\bf v}(q)\,\delta {\bf u}(q)^\top\biggr].
\end{aligned}
\ee

\subsubsection*{Evaluation of $\mathscr I_2$}

We define 
\be
\label{psi2}
\Psi_2(p)=-\tr\bigl(\Gamma(q)^{-1}\,\wt C_\infty(q,p)\,\Gamma(p)\,\delta C_\infty(p,q)\,{\bf v}(q)\,{\bf u}(q)^\top\bigr),
\ee
assuming $q\in\gamma$, and apply Lemma~\ref{lemma:Cauchy}, where, this time, $b=0$, i.e. we have only a simple pole for $p\to q$.
A similar local analysis shows that the only poles of $\Psi_2(p)$ outside of $\gamma$  are at the points of the Tyurin divisor $T$  (not at $\infty$, not at $\wt T$) and along $\gamma$ only a simple pole at $q$.
Let us first analyze the remaining singularities $p=\infty$, $p=t_j\in\Supp(T)$, and $p=\wt t_k\in\Supp(\wt T)$.
First, we claim that $p=\infty$ and $p=\wt t_k\in\Supp(\wt T)\setminus\Supp(T)$ are not poles of $\Psi_2$.

\begin{itemize}
\item At $p=\infty$, $\wt C_\infty(q,p)$ has a zero and $\delta C_\infty(p,q)$ is holomorphic because the pole at $p=\infty$ of $C_\infty(p,q)$ has a constant residue (independent of the parameters $x\in\mathcal X$ with respect to which $\delta$ acts) hence the pole disappears after applying $\delta$. 
\item At $p=\wt t_k\in\Supp(\wt T)\setminus\Supp(T)$, $\wt C_\infty(q,p)\,\Gamma(p)$ is regular hence $\Psi_2$ has no pole at $p=\wt t_k$.
\end{itemize}

Near $p=q$ in a local holomorphic coordinate $\zeta:\mathcal U\to\C$ with $p,q\in \mathcal U$, using~\eqref{eq:defA}, we find
\be
\begin{aligned}
\wt C_\infty(q,p)\,\Gamma(p)\, \delta C_\infty(p,q)\,&=\,
-\frac{\d\zeta(p)\,\d\zeta(q)}{\zeta(p)-\zeta(q)}\,\Gamma_\pm(q)\,\delta A_\zeta(\zeta(q))\,+\,O(1)\,.
\end{aligned}
\ee

Near $p=t_j\in\Supp(T)$ we write
\be
\begin{aligned}
\wt C_\infty(q,p)\,\Gamma(p)\, \delta C_\infty(p,q)\,
&=\,\wt C_\infty(q,p)\,\Gamma(p)\,G_j(p)\,\delta\bigl(G_j(p)^{-1} \,C_\infty(p,q)\bigr)\,
\\
&\qquad +\,\wt C_\infty(q,p)\,\Gamma(p)\,\delta G_j(p)\,G_j(p)^{-1}\, C_\infty(p,q)\,
\end{aligned}
\ee
and, at $p=t_j$, the first term in the right-hand side is regular while the second one has a pole.

Finally, Lemma~\ref{lemma:Cauchy} gives
\be
\label{I2final}
\mathscr I_2=-{\bf u}(q)^\top\,\delta A(q)\,{\bf v}(q)\,+\,\sum_{j}\res{p=t_j}\tr\Bigl(\Gamma(q)^{-1}\,\wt C_\infty(q,p)\,\Gamma(p)\,\delta G_j(p)\,G_j(p)^{-1}\, C_\infty(p,q)\,{\bf v}(q)\,{\bf u}(q)^\top\Bigr).
\ee
where $A(q)=A_\zeta(\zeta(q))\d\zeta(q)$.
We observe that although $A(q)$ is not well-defined as a differential (it is an affine connection and it depends on the choice of local holomorphic coordinate $\zeta$), $\delta A$ is, on the other hand, a well-defined differential because the affine transformation under change of coordinates is independent of the deformation variables $x$.

\subsubsection*{Evaluation of $\mathscr I_3$}

We define 
\be
\label{psi3}
\Psi_3(p)=-\tr\bigl(\Gamma(q)^{-1}\,\wt C_\infty(q,p)\,\Gamma(p)\,C_\infty(p,q)\,\delta {\bf v}(q)\,{\bf u}(q)^\top\bigr),
\ee
 assuming $q\in\gamma$, and apply Lemma~\ref{lemma:Cauchy}.
 
A similar inspection yields that $\Psi_3(p)$ has no singularities for $p\not\in\gamma$.

As $p\to q$ from the left ($+$) or right ($-$) we have, in a local holomorphic coordinate $\zeta:\mathcal U\to\C$ with $p,q\in \mathcal U$ and using~\eqref{eq:defA},
\be
\begin{aligned}
\wt C_\infty(q,p)\,\Gamma(p)\, C_\infty(p,q)\,&=\,
\frac{\d\zeta(p)}{\zeta(p)-\zeta(q)}\Bigl(-\Gamma_\pm(q)\,A_\zeta(\zeta(q))\d\zeta(q)+\wt A_\zeta(\zeta(q))\d\zeta(q)\,\Gamma_\pm(q)-\d\Gamma_\pm(q)\Bigr)
\\
&\qquad -\frac{\Gamma_\pm(q)\,\d\zeta(p)\,\d\zeta(q)}{\bigl(\zeta(p)-\zeta(q)\bigr)^2}+O(1)\,.
\end{aligned}
\ee
Once again, plugging the above expression  into $\Psi_3 $ \eqref{psi3} shows that the second order pole has a singular part independent of the boundary value because ${\bf u}^\top\!(q) \Gamma_+^{-1}(q) = {\bf u}^\top\!(q) \Gamma_-^{-1}(q)$, and hence we can apply Lemma~\ref{lemma:Cauchy} to obtain
\be
\label{I3final}
\begin{aligned}
\mathscr I_3&=-\frac 12\tr\biggl[\Bigl(
A_\zeta(\zeta(q))\d \zeta(q)\,-\,\Gamma_+(q)^{-1}\wt A_\zeta(\zeta(q))\d\zeta(q)\,\Gamma_+(q)\,+\,\Gamma_+(q)^{-1}\d\Gamma_{+}(q)\Bigr)\,\delta {\bf v}(q)\,{\bf u}(q)^\top\biggr]
\\
&\quad-\frac 12\tr\biggl[\Bigl(
A_\zeta(\zeta(q))\d \zeta(q)\,-\,\Gamma_-(q)^{-1}\wt A_\zeta(\zeta(q))\d\zeta(q)\,\Gamma_-(q)\,+\,\Gamma_-(q)^{-1}\d\Gamma_{-}(q)\Bigr)\,\delta {\bf v}(q)\,{\bf u}(q)^\top\biggr].
\end{aligned}
\ee

\subsubsection*{Proof of Theorem~\ref{thm:FayMalgrange}}
Combining the above contributions for $\mathscr I_1$ \eqref{I1final}, $\mathscr I_2$ \eqref{I2final},  and $\mathscr I_3$ \eqref{I3final}  in~\eqref{eq:dlogintermediate}, via \eqref{RdK},  we obtain
\be\label{eq:last}
\delta\ln\tau\,=\,\int_{\gamma}\delta({\bf u}^\top\,\d {\bf v})\,
+\,\int_{\gamma} \tr\biggl( \frac 12(\Gamma_+^{-1}\,\wt\nabla \Gamma_++\Gamma_-^{-1}\,\wt\nabla \Gamma_-)\delta({\bf v}{\bf u}^\top)\biggr)\,+\,\mathscr T
\ee
where $\wt\nabla = \d - \wt A$ is the Fay connection associated with the Cauchy kernel $\wt C_\infty$ (suppressing the explicit indication of the nonspecial degree $g$ divisor $D$ which is immaterial in this formula, as it can be checked that the correction term drops in the formula, using the assumption \eqref{nonsing} and the cyclic property of the trace) and
\be
\label{430}
\mathscr T\,=\,-\int_{q\in\gamma}\sum_{j}\res{p=t_j}\tr\Bigl(\Gamma(q)^{-1}\,\wt C_\infty(q,p)\,\Gamma(p)\,\delta G_j(p)\,G_j(p)^{-1}\, C_\infty(p,q)\,{\bf v}(q)\,{\bf u}(q)^\top\Bigr)\,, 
\ee
coming from the integration with respect to $q$ of the residue sum in \eqref{I2final}. 
We can convert also this integral into a sum of residues using the jump condition for $\Gamma$ in \eqref{jump}.
Observe now that 
\be
\Gamma_+^{-1}\,\wt\nabla\Gamma_+\,=\,J^{-1}\,\Gamma_-^{-1}\,\wt\nabla\Gamma_-\,J\,+\,J^{-1}\,\d J\,.
\ee
Thus, by the cyclic property of the trace in \eqref{eq:last},
\be
\frac 12 \tr\Bigl((\Gamma_+^{-1}\,\wt\nabla \Gamma_++\Gamma_-^{-1}\,\wt\nabla \Gamma_-)\delta({\bf v}{\bf u}^\top)\Bigr)\,=\,\frac 12\tr\Bigl(\Gamma_-^{-1}\,\wt\nabla\Gamma_-\bigl(\delta({\bf v}{\bf u}^\top)\,+\,J\,\delta({\bf v}{\bf u}^\top)\,J^{-1}\bigr)
\,+\,J^{-1}\d J\delta({\bf v}{\bf u}^\top)\Bigr)
\ee
Due to the orthogonality assumption  of the vectors ${\bf u}, {\bf v}$, \eqref{nonsing},  we have $(J-\1)^2=0$ which implies $J\,\delta J\,+\,\delta J\,J\,=\,2\delta J$ . Hence, using $\delta({\bf v}{\bf u}^\top)=\frac 1{2\pi\i }\delta J$,
\be
\delta({\bf v}{\bf u}^\top)\,+\,J\,\delta({\bf v}{\bf u}^\top)\,J^{-1}\,=\,\frac 1{\pi\i }\delta J\,J^{-1}
\ee
and so
\be
\frac 12 \tr\Bigl((\Gamma_+^{-1}\,\wt\nabla \Gamma_++\Gamma_-^{-1}\,\wt\nabla \Gamma_-)\delta({\bf v}{\bf u}^\top)\Bigr)\,=\,\frac 1{2\pi\i }\tr\Bigl(\Gamma_-^{-1}\,\wt\nabla\Gamma_-\,\delta J\,J^{-1}\Bigr)\,+\frac 12\tr\Bigl(J^{-1}\d J\delta({\bf v}{\bf u}^\top)\Bigr).
\ee
It is easy to check that
\be
\tr\Bigl(J^{-1}\d J\delta({\bf v}{\bf u}^\top)\Bigr)\,=\,2\pi\i \,\tr\Bigl(\d({\bf v}{\bf u}^\top)\,\delta({\bf v}{\bf u}^\top)\Bigr)\,=\,\frac 1{2\pi\i }\,\tr\Bigl(\d J\,J^{-1}\,\delta J\,J^{-1}\Bigr)\,.
\ee
Finally, we compute $\mathscr T$ in \eqref{430} as
\be
\begin{aligned}
\mathscr T\,=\,\frac 1{2\pi\i }\sum_{j}\res{p=t_j}\int_{q\in\gamma}\tr\Bigl(\Delta[\Gamma(q)^{-1}]\,\wt C_\infty(q,p)\,\Gamma(p)\,\delta G_j(p)\,G_j(p)^{-1}\, C_\infty(p,q)\Bigr)\,.
\end{aligned}
\ee
The inner integral then can be evaluated by a standard application of Cauchy theorem, noting that the expression $\tr\bigl(\Gamma(q)^{-1}\,\wt C_\infty(q,p)\,\Gamma(p)\,\delta G_j(p)\,G_j(p)^{-1}\, C_\infty(p,q)\bigr)$ has a pole at $q=p$ only (of order at most two), while the singularities at $q\in\Supp(T),\Supp(\wt T),\infty$ are removable, as it can be checked by the arguments detailed above, as
\be
\begin{aligned}
&\int_{q\in\gamma}\tr\Bigl(\Delta[\Gamma(q)^{-1}]\,\wt C_\infty(q,p)\,\Gamma(p)\,\delta G_j(p)\,G_j(p)^{-1}\, C_\infty(p,q)\Bigr)
\\&\qquad =\,2\pi\i \,\res{q=p}\tr\Bigl(\Gamma(q)^{-1}\,\wt C_\infty(q,p)\,\Gamma(p)\,\delta G_j(p)\,G_j(p)^{-1}\, C_\infty(p,q)\Bigr)
\\&\qquad =\,2\pi\i \,\tr\Bigl(\bigl(A(p)\,-\,\Gamma^{-1}(p)\,\wt A(p)\,\Gamma(p)\,+\,\Gamma^{-1}(p)\,\d\Gamma(p)\bigr)\delta G_j(p)\,G_j(p)^{-1}\Bigr)
\end{aligned}
\ee

Finally, assembling all pieces in~\eqref{eq:last},
\be
\label{eq:verylast}
\begin{aligned}
\delta\ln\tau \,&=\,\frac1{2\pi\i }\int_\gamma\tr\Bigl(\Gamma^{-1}_-\,\wt\nabla\Gamma_-\,\delta J\,J^{-1}\Bigr)\\
&\qquad +\,\sum_{j}\res{t_j}\tr\Bigl(\bigl(\Gamma^{-1}\,\d \Gamma \,-\, \Gamma^{-1}\wt A \Gamma\,+\,A\bigr)\,\delta G_j\,G_j^{-1}\Bigr)\\
&\qquad +\,\int_{\gamma}\delta\bigl({\bf u}^\top\,\d {\bf v}\bigr)\,+\,\frac 1{4\pi\i }\int_\gamma\tr\Bigl(\d J\,J^{-1}\,\delta J\,J^{-1}\Bigr)
\end{aligned}
\ee
which is the formula to be proved.
\QED


\begin{thebibliography}{99}

\bibitem{BaikDeiftSuidan}
J.~Baik, P.~Deift, T.~Suidan.
Combinatorics and random matrix theory.
Grad. Stud. Math., 172.
\textit{American Mathematical Society, Providence, RI,} 2016.

\bibitem{BertoOPell}
M.~Bertola.
Nonlinear steepest descent approach to orthogonality on elliptic curves.
J. Approx. Theory~\textbf{276} (2022), Paper No.~105717, 33~pp.

\bibitem{BertoPade}
M.~Bertola.
Pad\'e approximants on Riemann surfaces and KP tau functions.
Anal. Math. Phys. \textbf{11} (2021), no.~4, Paper No.~149, 38~pp.

\bibitem{BertolaCafassoTransition}
M.~Bertola, M.~Cafasso.
The transition between the gap probabilities from the Pearcey to the Airy process---a Riemann-Hilbert approach.
Int. Math. Res. Not. IMRN 2012, no. 7, 1519--1568.

\bibitem{BertolaCafasso3}
M.~Bertola, M.~Cafasso.
Fredholm determinants and pole-free solutions to the noncommutative Painlev\'e II equation.
Comm. Math. Phys. \textbf{309} (2012), no.~3, 793--833.

\bibitem{BertolaNortonRuzza}
M.~Bertola, C.~Norton, G.~Ruzza.
Higgs fields, non-abelian Cauchy kernels and the Goldman symplectic structure.
Nonlinearity \textbf{37} (2024), no. 3, Paper No. 035013, 40 pp.

\bibitem{Borodin2000}
A.~Borodin.
Riemann-Hilbert problem and the discrete Bessel kernel.
Internat. Math. Res. Notices 2000, no.~9, 467--494.

\bibitem{BorodinDeift2002}
A.~Borodin, P.~Deift.
Fredholm determinants, Jimbo--Miwa--Ueno $\tau$-functions, and representation theory.
Comm. Pure Appl. Math. \textbf{55} (2002), no.~9, 1160--1230.

\bibitem{BorodinOlshanski2000}
A.~Borodin, G.~Olshanski.
Distributions on partitions, point processes, and the hypergeometric kernel.
Comm. Math. Phys. \textbf{211} (2000), no.~2, 335--358.

\bibitem{Deift1999}
P.~Deift.
\newblock Integrable operators.
In \emph{Differential Operators and Spectral Theory}, volume 189 of \emph{Amer. Math. Soc. Transl. Ser. 2}, pages 69--84.
\textit{American Mathematical Society, Providence, RI,} 1999.

\bibitem{Deift1999Book}
P.~Deift.
Orthogonal polynomials and random matrices: a Riemann--Hilbert approach.
Courant Lect. Notes Math., 3.
\textit{New York University, Courant Institute of Mathematical Sciences, New York; American Mathematical Society, Providence, RI,} 1999.

\bibitem{DIZ1997}
P.~Deift, A.R. Its, X.~Zhou.
A Riemann--Hilbert approach to asymptotic problems arising in the theory of random matrix models, and also in the theory of integrable statistical mechanics.
Ann. of Math. (2) \textbf{146} (1997), no.~1, 149--235.

\bibitem{DeiftZhou}
P.~Deift, X.~Zhou.
A steepest descent method for oscillatory Riemann--Hilbert problems.
Bull. Amer. Math. Soc. (N.S.) \textbf{26} (1992), no.~1, 119--123.

\bibitem{FayTheta}
J.D.~Fay.
Theta functions on Riemann surfaces.
Lecture Notes in Math., Vol. 352.
\textit{Springer-Verlag, Berlin-New York,} 1973.

\bibitem{Gakhov}
F.D.~Gakhov.
Boundary value problems.
Translation edited by I. N. Sneddon.
\textit{Pergamon Press, Oxford; Addison-Wesley Publishing Co., Inc., Reading, Mass.-London,} 1966.

\bibitem{Girotti2014}
M.~Girotti.
Riemann--Hilbert approach to gap probabilities for the Bessel process.
Phys. D \textbf{295/296} (2015), 103--121.

\bibitem{GusmanRodin}
S.Ja.~Gusman, Ju.L.~Rodin.
The kernel of an integral of Cauchy type on closed Riemann surfaces.
Sibirsk. Mat. Ž.~\textbf{3} (1962), 527--531. 

\bibitem{Neitzke}
Q. Hao, A. Neitzke.
A new construction of $c=1$ Virasoro blocks.
Ann. Henri Poincar\'e (2025).

\bibitem{HarnadIts2002}
J.~Harnad, A.R. Its.
Integrable Fredholm operators and dual isomonodromic deformations.
Comm. Math. Phys. \textbf{226} (2002), no.~3, 497--530.

\bibitem{IIK1990}
A.R. Its, A.G. Izergin, V.E. Korepin.
Temperature correlators of the impenetrable Bose gas as an integrable system.
Comm. Math. Phys. \textbf{129} (1990), no.~1, 205--222.

\bibitem{IIKV1992}
A.R. Its, A.G. Izergin, V.E. Korepin, G.G. Varzugin.
Large time and distance asymptotics of field correlation function of impenetrable bosons at finite temperature.
Phys. D \textbf{54} (1992), no.~4, 351--395.

\bibitem{JMMS1980}
M.~Jimbo, T.~Miwa, Y.~M\^ori, M.~Sato.
Density matrix of an impenetrable Bose gas and the fifth Painlevé transcendent.
Phys. D \textbf{1} (1980), no.~1, 80--158.

\bibitem{KorepinSlavnov1990}
V.E. Korepin, N.A. Slavnov.
The time dependent correlation function of an impenetrable Bose gas as a Fredholm minor. I.
Comm. Math. Phys. \textbf{129} (1990), no.~1, 103--113.

\bibitem{ItsIzerginKorepinSlavnov}
A.R.~Its, A.G.~Izergin, V.E.~Korepin, N.A.~Slavnov.
Differential equations for quantum correlation functions.
Internat. J. Modern Phys. B \textbf{4} (1990), no. 5, 1003--1037.

\bibitem{Krichever1}
I.~Krichever.
Vector bundles and Lax equations on algebraic curves.
Comm. Math. Phys. \textbf{229} (2002), no.~2, 229--269.

\bibitem{Krichever2}
I.~Krichever.
Isomonodromy equations on algebraic curves, canonical transformations and Whitham equations.
Mosc. Math. J. \textbf{2} (2002), no.~4, 717--752, 806.

\bibitem{Rodin}
Yu.L.~Rodin.
The Riemann boundary problem on Riemann surfaces.
Math. Appl. (Soviet Ser.), 16.
\textit{D. Reidel Publishing Co., Dordrecht,} 1988.

\bibitem{Holo}
M.~Sato, T.~Miwa, M.~Jimbo.
Holonomic quantum fields. II. The Riemann--Hilbert problem.
Publ. Res. Inst. Math. Sci. \textbf{15} (1979), no.~1, 201--278.

\bibitem{Soshnikov}
A.~Soshnikov.
Determinantal random point fields.
Uspekhi Mat. Nauk \textbf{55} (2000), no. 5(335), 107--160; reprinted in
Russian Math. Surveys \textbf{55} (2000), no. 5, 923--975

\bibitem{TracyWidom1994Airy}
C.A. Tracy, H.~Widom.
Level-spacing distributions and the Airy kernel.
Comm. Math. Phys. \textbf{159} (1994), no.~1, 151--174.

\bibitem{TracyWidom1994Bessel}
C.A. Tracy, H.~Widom.
Level spacing distributions and the Bessel kernel.
Comm. Math. Phys. \textbf{161} (1994), no.~2, 289--309.

\bibitem{TracyWidom1994F}
C.A. Tracy, H.~Widom.
Fredholm determinants, differential equations and matrix models.
Comm. Math. Phys. \textbf{163} (1994), no.~1, 33--72.

\bibitem{Tyurin1}
A.N.~Tyurin.
The classification of vector bundles over an algebraic curve of arbitrary genus (in Russian).
Izv. Akad. Nauk SSSR Ser. Mat. \textbf{29} (1965), 657--688.

\bibitem{Tyurin2}
A.N.~Tyurin.
Classification of $n$-dimensional vector bundles over an algebraic curve of arbitrary genus (in Russian).
Izv. Akad. Nauk SSSR Ser. Mat. \textbf{30} (1966), 1353--1366.
English translation in American Mathematical Society Translations - Series 2 \textbf{73} (1968).

\bibitem {Zverovich}
\`{E}.I.~Zverovi\v{c}.
Boundary value problems in the theory of analytic functions in H\"older classes on Riemann surfaces.
Uspehi Mat. Nauk {\bf 26} (1971), no. 1(157), 113--179. 
English translation: Russian Math. Surveys {\bf 26} (1971), no.~1, 117--192.

\end{thebibliography}
\end{document}